\documentclass[11pt,letterpaper]{article}
\usepackage[T1]{fontenc}
\usepackage[utf8]{inputenc}
\usepackage{lmodern}
\usepackage{amsmath,amssymb,bm}
\usepackage[margin=0.92in,top=0.83in,bottom=0.88in,footskip=0.40in]{geometry}
\usepackage{graphicx,booktabs,array,longtable,flafter,float}
\usepackage{xcolor}
\usepackage[hyphens]{url}
\usepackage[unicode,colorlinks=true,linkcolor=linkblue,urlcolor=linkblue,citecolor=linkblue,bookmarksnumbered=true,pdfdisplaydoctitle=true]{hyperref}
\usepackage[natbibapa,notocbib]{apacite}
\definecolor{linkblue}{RGB}{18,72,91}
\makeatletter

\renewcommand\@makecaption[2]{\vskip7pt\noindent\parbox{\linewidth}{\small\raggedright\textbf{#1.} #2\par}\vskip2pt}
\makeatother
\input{glyphtounicode}
\newlength{\tablewidth}
\makeatletter\NAT@longnamesfalse\makeatother
\pdfglyphtounicode{parenleftbig}{0028}
\pdfglyphtounicode{parenleftBig}{0028}
\pdfglyphtounicode{parenleftbigg}{0028}
\pdfglyphtounicode{parenleftBigg}{0028}
\pdfglyphtounicode{parenrightbig}{0029}
\pdfglyphtounicode{parenrightBig}{0029}
\pdfglyphtounicode{parenrightbigg}{0029}
\pdfglyphtounicode{parenrightBigg}{0029}
\pdfglyphtounicode{bracketleftbig}{005B}
\pdfglyphtounicode{bracketleftBig}{005B}
\pdfglyphtounicode{bracketleftbigg}{005B}
\pdfglyphtounicode{bracketleftBigg}{005B}
\pdfglyphtounicode{bracketrightbig}{005D}
\pdfglyphtounicode{bracketrightBig}{005D}
\pdfglyphtounicode{bracketrightbigg}{005D}
\pdfglyphtounicode{bracketrightBigg}{005D}
\pdfglyphtounicode{braceleftbig}{007B}
\pdfglyphtounicode{braceleftBig}{007B}
\pdfglyphtounicode{braceleftbigg}{007B}
\pdfglyphtounicode{braceleftBigg}{007B}
\pdfglyphtounicode{bracerightbig}{007D}
\pdfglyphtounicode{bracerightBig}{007D}
\pdfglyphtounicode{bracerightbigg}{007D}
\pdfglyphtounicode{bracerightBigg}{007D}
\pdfglyphtounicode{radicalbig}{221A}
\pdfglyphtounicode{radicalBig}{221A}
\pdfglyphtounicode{radicalbigg}{221A}
\pdfglyphtounicode{radicalBigg}{221A}
\pdfglyphtounicode{summationdisplay}{2211}
\pdfglyphtounicode{summationtext}{2211}
\pdfglyphtounicode{productdisplay}{220F}
\pdfglyphtounicode{producttext}{220F}
\pdfglyphtounicode{hatwide}{02C6}
\pdfglyphtounicode{hatwider}{02C6}
\pdfglyphtounicode{hatwidest}{02C6}
\AtBeginDocument{
  
  \renewcommand{\doi}[1]{\url{https://doi.org/#1}}
  }
\title{RPM-GPT: Learning explicit rock-physics models from~elastic~observations}
\newcommand{\PDFauthors}{Fansheng Xiong, Jiawei Liu}
\author{Fansheng Xiong\textsuperscript{1}\qquad Jiawei Liu\textsuperscript{2}\\[0.4em]
  {\small\textsuperscript{1}\,Beijing Institute of Mathematical Sciences and Applications, Beijing 101408, China}\\
  {\small\textsuperscript{2}\,Advanced Institute for Materials Research, Tohoku University, Sendai, Japan}}

\date{}
\hypersetup{pdftitle={RPM-GPT: Learning explicit rock-physics models from elastic observations},pdfauthor={\PDFauthors},pdfkeywords={rock physics, equation discovery, mineral composition, dispersion and attenuation, porosity inversion, cross-well prediction}}
\begin{document}
\maketitle
\pdfbookmark[1]{Abstract}{rpm.abstract}
\begin{abstract}
Constructing a rock-physics model from elastic measurements involves identifying how mineral composition, pore structure, and fluid properties contribute to the observed response. We introduce RPM-GPT, a framework that learns to propose explicit constitutive relations from a library of classical rock-physics models. Two autoregressive Transformers generate complementary representations: executable programs that combine mineral mixing, dry-frame elasticity, and fluid substitution, and compact equations for individual observables. Free coefficients are fitted to the training observations, and candidates are ranked by validation error and model complexity. Across five independent training runs, the generating structure ranked first in 664 of 675 synthetic trials involving 78 programs present in the training corpus. For 34 measured frequency-response curves from tight sandstone and granite, a squirt-flow model predicted Young's modulus more accurately than a constant baseline in all four test groups, whereas the constant gave lower errors for extensional loss in all four. At the Illinois Basin--Decatur Project, including a gamma-ray term increased the cross-well $R^2$ for upper-zone P-wave velocity from 0.055 to 0.594 between training wells CCS1 and CCS2. In the reservoir-bearing lower zone, a porosity-only relation yielded S-wave velocity correlations of 0.943 and 0.930 at test wells VW1 and VW2. The middle-zone shear-velocity relation transferred poorly across wells. Among the models compared, a zonally calibrated stiff-sand model gave the lowest errors in porosity inversion from log-derived acoustic impedance, with root-mean-square differences from logged total porosity of 1.93 and 2.17 percentage points at the two test wells.
\end{abstract}

\par

\section{Introduction}

Rock-physics models relate mineral composition, pore structure, fluid properties, and effective pressure to elastic moduli, density, and wave speeds. Even a small amount of cement at grain contacts can substantially increase compressional and shear velocities in sandstones with similar porosity and mineral composition (\citealp{DvorkinNur1996}). Changing the viscosity of the saturating fluid in a given specimen can shift the frequency range of elastic dispersion (\citealp{YinEtAl2017}). Constructing a forward model from a limited set of velocity, density, or modulus measurements therefore requires choosing a constitutive relation consistent with the rock fabric and determining which parameters can be constrained by the data. Both considerations affect the reliability of predictions at other pressures, frequencies, or wells.\par

\citet{MavkoEtAl2020} summarize the theory and laboratory evidence for constituent elasticity, effective-medium modeling, and fluid substitution in \emph{The Rock Physics Handbook}. For a saturated sandstone, a typical modeling procedure is to select mineral endmembers based on lithology, calculate the effective mineral moduli, estimate dry-frame stiffness from a compaction or cementation relation, and apply fluid substitution to obtain the wave speeds. Studies of North Sea sandstones illustrate the importance of the dry-frame model: at a given porosity, cement at grain contacts and cement within larger pores have markedly different effects on velocity (\citealp{DvorkinNur1996}; \citealp{AvsethEtAl2000}). Rock-physics templates represent these diagenetic scenarios as elastic trends that can be recognized in well logs (\citealp{AvsethEtAl2005}). Other widely used relations are based directly on experimental observations. \citet{WyllieEtAl1956} expressed slowness as a volume-weighted average of matrix and fluid slownesses. \citet{HanEtAl1986} quantified the effects of porosity and clay content on sandstone velocities, and \citet{EberhartPhillipsEtAl1989} extended the empirical description to include effective pressure. Together, these models provide physically motivated building blocks and reference relations for testing a data-driven approach.\par

Frequency-dependent measurements offer a complementary means of examining frame and fluid effects. Pressure equilibration between fluid patches in partially saturated rocks (\citealp{White1975}) and squirt flow between compliant and stiffer pores (\citealp{GurevichEtAl2010}) can both produce dispersion and attenuation. Although both mechanisms can increase the modulus with frequency, their loss peaks reflect different characteristic flow lengths and relaxation times. The measurements of \citet{YinEtAl2017}, in which pressure and fluid viscosity were varied for a single tight sandstone specimen, allow these effects to be examined experimentally. In our laboratory tests, we assess modulus and loss separately and distinguish the low-frequency measurement band from the isolated ultrasonic measurement.\par

Machine learning has been used to approximate rock-physics calculations and to infer explicit functional relationships. \citet{FengEtAl2023} generated training examples using theoretical models to predict shear velocity from compressional velocity and conventional well logs. \citet{SunYang2023} developed a rational function neural network (RafNN) to extract explicit relations among rock moduli, mineral stiffness, porosity, and fluid properties. Their field analysis included screening observations according to gamma-ray response and deviations from Gassmann predictions. \citet{ChenEtAl2023} applied symbolic regression to estimate formation resistivity factor and permeability in six carbonate wells. For joint P- and S-wave velocity modeling, an additional requirement is that the predictions share consistent mineral properties, shear modulus, and density. Representing a rock-physics model as a program with reusable intermediate quantities provides a direct way to enforce this consistency.\par

GPT-based approaches in petroleum geoscience differ considerably in what they generate. \citet{PetroGPT2023} adapted a language model to Chinese petroleum texts. \citet{EckrothEtAl2023} combined domain-specific question answering with documents and a knowledge graph. \citet{LuoXiao2026} integrated a language model with tools for well-log processing and interpretation, and \citet{RenEtAl2026} coupled similar agents to seismic processing and interpretation for shale oil. RockGPT represents discrete image features as tokens to reconstruct a three-dimensional digital rock from a single two-dimensional slice (\citealp{ZhengZhang2022}). Our objective is different: to generate constitutive equations that can be evaluated at new porosities, pressures, or frequencies. The representation must therefore encode physical quantities and operations and yield predictions that can be compared directly with the measured observables.\par

Methods for discovering scientific equations provide a basis for constructing such a representation. \citet{SchmidtLipson2009} searched experimental trajectories for analytical laws. \citet{BruntonEtAl2016} used sparse regression to select dynamical terms from a function library, and \citet{RudyEtAl2017} extended this approach to spatial and temporal derivatives. \citet{UdrescuTegmark2020} exploited dimensional analysis, symmetry, and separability to reduce the symbolic search space. Generative approaches can also learn a structural prior from existing expressions. \citet{BiggioEtAl2021} predicted expression skeletons from synthetic input--output pairs, whereas \citet{KamiennyEtAl2022} also inferred and refined numerical constants. In LLM-SR, a language model proposes parameterized programs and uses the quality of their numerical fits to guide subsequent proposals (\citealp{ShojaeeEtAl2025}).\par

\citet{XuEtAl2025} developed EqGPT to infer governing partial differential equations (PDEs) from space--time observations. Their approach extracts 221 PDE structures from a mathematics handbook and uses 56 tokens to represent terms, including derivatives, and the operations that combine them. The generator learns the arrangement of these terms; fitting the candidate equations to observations supplies their coefficients, provides a ranking, and guides further training. Rock-physics observations, by contrast, commonly describe the material response over a range of porosities, pressures, or frequencies. Even predicting a single wave speed may require the successive evaluation of mineral, dry-frame, and saturated moduli. Joint P- and S-wave predictions must also share the same shear modulus and density. A handbook-based representation of rock-physics models must therefore preserve the dependencies among intermediate quantities, mineral endmembers, and fluid conditions.\par

Here we extend the handbook-based approach of EqGPT to rock-physics constitutive modeling and develop RPM-GPT. Physical variables, constants, and operations drawn from classical models are encoded as either executable constitutive programs or compact explicit equations. The generators learn to propose candidate structures from these sequences, while laboratory or well-log observations are used to estimate continuous parameters and select among the candidates. We first examine structural recovery and extrapolation using synthetic data generated by classical models and then evaluate predictions of modulus and loss against laboratory frequency measurements. For the field application, we use data from the Illinois Basin--Decatur Project (IBDP). Following the well allocation of \citet{LiuEtAl2024}, we establish velocity relations using wells CCS1 and CCS2 and evaluate velocity prediction and porosity inversion at wells VW1 and VW2.\par

\section{Methods}

\subsection{Rock-physics forward problem and model library}

The model library follows the conventional rock-physics workflow from mineral composition and dry-frame elasticity to saturated wave speeds (\citealp{AvsethEtAl2005}; \citealp{MavkoEtAl2020}). Each model specifies the units of its inputs, the applicable pore and fluid conditions, and its free parameters. Given the rock properties and measurement conditions $\boldsymbol x_n$, a candidate equation structure $P$ with parameters $\boldsymbol\theta$ predicts the elastic observations as\par

\begin{equation}\label{eq1}
\widehat{\boldsymbol y}_n=F_P(\boldsymbol x_n;\boldsymbol\theta).
\end{equation}

\begin{figure}[htbp]\centering

\resizebox{\linewidth}{!}{\input{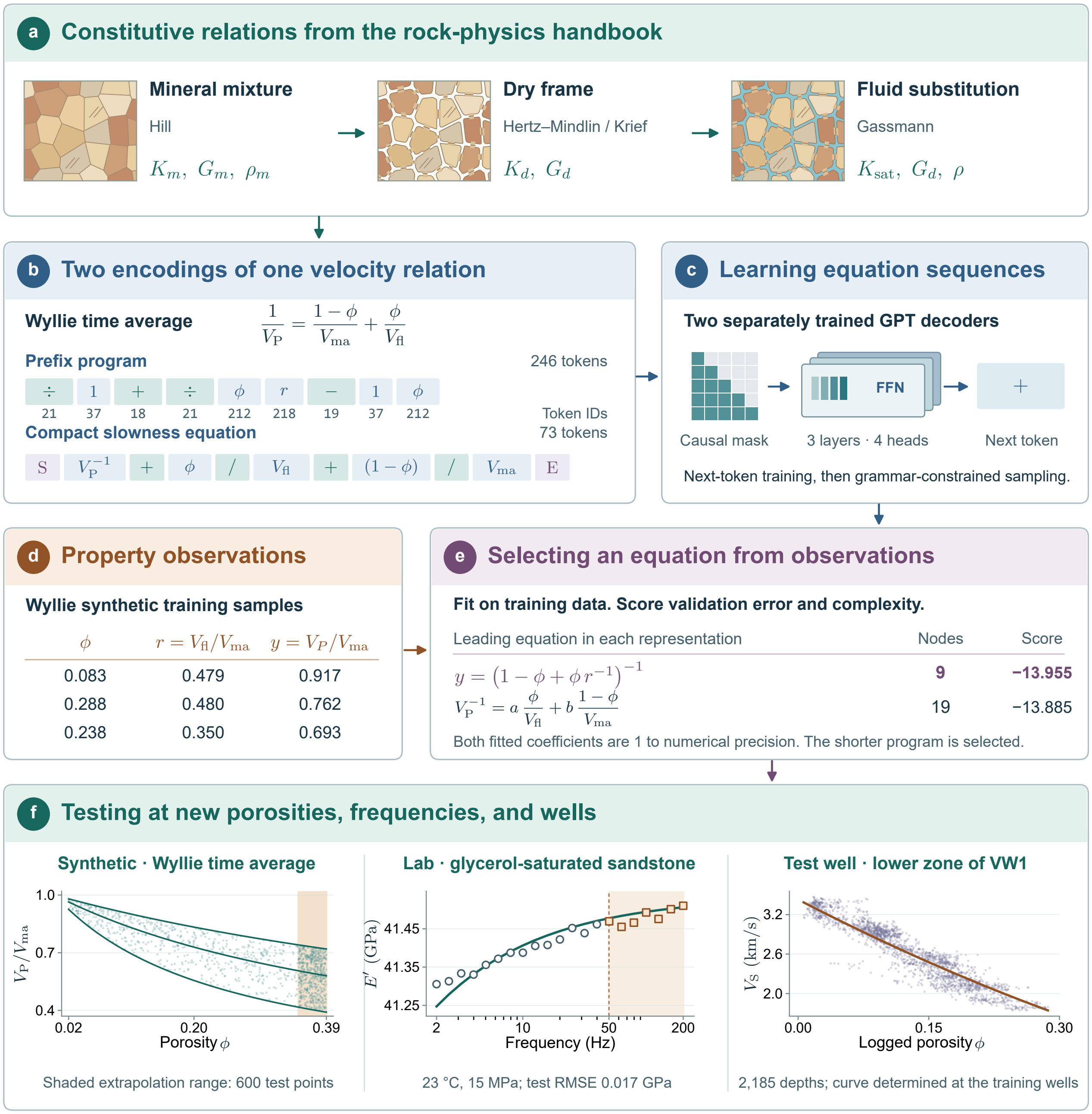}}

\caption{Construction and testing of a rock-physics equation. (a) Mineral, frame, and fluid relations supply building blocks. (b) Wyllie time average in prefix and compact notation. Each box is one token. The prefix numbers are vocabulary IDs; $\div,+,-$ encode DIV, ADD, SUB, and $V_{\mathrm P}^{-1}$ and $(1-\phi)$ denote the compact tokens iVp and omphi. (c) Each decoder learns its own sequences. (d) Three training samples, with $r=V_{\mathrm{fl}}/V_{\mathrm{ma}}$ and $y=V_{\mathrm P}/V_{\mathrm{ma}}$. (e) Candidate scores favor the shorter program. (f) Left, Wyllie curves for $r=0.20$, 0.35, and 0.50, from bottom to top. Center, glycerol-saturated sandstone at 23 \ensuremath{^\circ}C and 15 MPa (\citealp{YinEtAl2017}). Circles mark 14 training frequencies at or below 50 Hz. Squares mark seven higher test frequencies up to 200 Hz (RMSE 0.017 GPa). \hyperref[fig4]{Figure 4} includes brine and \hyperref[tab8]{Table 8} summarizes all conditions. Right, the lower-zone shear equation fitted at the training wells and evaluated at VW1.}\label{fig1}

\end{figure}

In the well-log application, the forward calculation takes logged porosity and a gamma-ray proxy for clay content as inputs. The shared model parameters are constrained by velocity logs from the training wells. During inversion, these parameters remain fixed, and porosity is varied to match the observed impedance. \hyperref[fig1]{Figure 1} illustrates the workflow from the physical variables of a velocity relation to its encoding, generation, and selection.\par

For a single mineral, the bulk modulus $K_m$, shear modulus $G_m$, and density $\rho_m$ are specified. For a two-mineral mixture, let $c$ denote the volume fraction of the second mineral within the solid. The \citet{Hill1952} average of the uniform-strain and uniform-stress estimates yields\par

\begin{equation}\label{eq2}
K_m=\frac{1}{2}\left[(1-c)K_1+cK_2+\left(\frac{1-c}{K_1}+\frac{c}{K_2}\right)^{-1}\right].
\end{equation}

The shear modulus $G_m$ is obtained by the same averaging procedure. The bounds of \citet{HashinShtrikman1963} provide an alternative description for isotropic mixtures. The dry-frame relations considered here include the Hertz--Mindlin contact modulus and the Krief stiffness factor,\par

\begin{equation}\label{eq3}
K_{HM}=\left[\frac{N^2(1-\phi_c)^2G_m^2P_e}{18\pi^2(1-\nu_m)^2}\right]^{1/3},\qquad A=(1-\phi)^{b/(1-\phi)}.
\end{equation}

Here $N$ is the coordination number, $P_e$ the effective pressure, $\nu_m$ the grain Poisson ratio, and $\phi_c$ the critical porosity (\citealp{Mindlin1949}; \citealp{NurEtAl1998}). The soft- and stiff-sand models interpolate between the contact and mineral moduli (\hyperref[tab1]{Table 1}), whereas the Krief model scales both mineral moduli by $A$ (\citealp{KriefEtAl1990}). Variations in cement geometry and compaction can thus yield different velocities at the same porosity (\citealp{DvorkinNur1996}; \citealp{GalEtAl1998}).\par

\begingroup\footnotesize\renewcommand{\arraystretch}{1.14}
\setlength{\tablewidth}{\dimexpr\linewidth-2\tabcolsep\relax}
\begin{longtable}{@{}>{\raggedright\arraybackslash}p{0.5000\tablewidth}>{\raggedright\arraybackslash}p{0.5000\tablewidth}@{}}
\caption{Static rock-physics relations in the model library}\label{tab1}\\\toprule
\textbf{Relation} & \textbf{Assumptions and inputs}\\\midrule
\endfirsthead
\multicolumn{2}{@{}l}{\footnotesize\itshape Table 1 (continued)}\\\toprule
\textbf{Relation} & \textbf{Assumptions and inputs}\\\midrule
\endhead
\midrule\endfoot
\bottomrule\endlastfoot
Reuss mixing, $K_R/\allowbreak{}K_1=(1-c+c/\allowbreak{}r)^{-1}$ & Two solid endmembers under uniform stress, $r=K_2/\allowbreak{}K_1$\\
Critical porosity, $K_d/\allowbreak{}K_m=1-\phi/\allowbreak{}\phi_c$; Krief, $K_d/\allowbreak{}K_m=A$ & Dry frame. The linear relation applies for $\phi<\phi_c$\\
Soft and stiff sand, $K_d=[t/\allowbreak{}(K_{HM}+u)+(1-t)/\allowbreak{}(K_m+u)]^{-1}-u$ & $t=\phi/\allowbreak{}\phi_c$. Use $u=4G_{HM}/\allowbreak{}3$ for soft sand and $4G_m/\allowbreak{}3$ for stiff sand\\
Contact cement, $K_d=N(1-\phi_c)(K_c+4G_c/\allowbreak{}3)S_n/\allowbreak{}6$ & Cement moduli $K_c,G_c$ and normal contact stiffness factor $S_n$\\
Dilute dry cracks, $K_m/\allowbreak{}K_d=1+16(1-\nu^2)\epsilon/\allowbreak{}[9(1-2\nu)]$ & Random thin cracks of density $\epsilon$ in a matrix with Poisson ratio $\nu$\\
Wyllie, $1/\allowbreak{}V_P=(1-\phi)/\allowbreak{}V_{ma}+\phi/\allowbreak{}V_{fl}$ & Volume-weighted matrix and fluid slowness (\citealp{WyllieEtAl1956})\\
Sandstone, $V_P=a_0+a_1\phi+a_2\sqrt C+a_3P+a_4\exp(-P/\allowbreak{}P_s)$ & Clay fraction $C$, effective pressure $P$ (kbar), $V_P$ (km/s) (\citealp{EberhartPhillipsEtAl1989})\\
\end{longtable}\endgroup

In scattering and effective-medium models, the effect of pore shape is represented by inclusion factors (\citealp{KusterToksoz1974}; \citealp{Berryman1980}). The differential effective-medium (DEM) model represents the progressive addition of pores (\citealp{Norris1985}). Our library includes both a numerical DEM solution at a specified pore aspect ratio and a $[1/1]$ Padé approximation for spherical dry pores, accurate through second order in porosity.\par

For connected pores saturated with a single fluid, \citet{Gassmann1951} relates the low-frequency saturated moduli to those of the dry frame. Given the fluid modulus $K_f$ and density $\rho_f$ at the prescribed conditions (\citealp{BatzleWang1992}) and the mineral densities $\rho_1,\rho_2$, the forward relations are\par

\begin{equation}\label{eq4}
K_{sat}=K_d+\frac{(1-K_d/K_m)^2}{\phi/K_f+(1-\phi)/K_m-K_d/K_m^2},\qquad G_{sat}=G_d.
\end{equation}

\begin{equation}\label{eq5}
\rho=(1-\phi)\left[(1-c)\rho_1+c\rho_2\right]+\phi\rho_f.
\end{equation}

\begin{equation}\label{eq6}
V_P=\sqrt{\frac{K_{sat}+4G_d/3}{\rho}},\qquad V_S=\sqrt{\frac{G_d}{\rho}}.
\end{equation}

Porosity is defined relative to the total rock volume. In the low-frequency limit, the saturated shear modulus is equal to the dry shear modulus; fluid substitution therefore affects shear-wave velocity only through density.\par

At finite frequency, pressure equilibration between saturation patches, relative fluid--frame motion, and squirt flow constitute distinct loss mechanisms. In the case of patchy saturation, patch geometry determines the characteristic scale of pressure diffusion (\citealp{Johnson2001}; \citealp{CarcionePicotti2006}). \hyperref[tab2]{Table 2} summarizes the physical inputs and program operations used to represent these mechanisms, where $\omega=2\pi f$.\par

\begingroup\footnotesize\renewcommand{\arraystretch}{1.14}
\setlength{\tablewidth}{\dimexpr\linewidth-4\tabcolsep\relax}
\begin{longtable}{@{}>{\raggedright\arraybackslash}p{0.3200\tablewidth}>{\raggedright\arraybackslash}p{0.4000\tablewidth}>{\raggedright\arraybackslash}p{0.2800\tablewidth}@{}}
\caption{Frequency-dependent models and their program operations}\label{tab2}\\\toprule
\textbf{Mechanism and relation} & \textbf{Geometry and inputs} & \textbf{Operations}\\\midrule
\endfirsthead
\multicolumn{3}{@{}l}{\footnotesize\itshape Table 2 (continued)}\\\toprule
\textbf{Mechanism and relation} & \textbf{Geometry and inputs} & \textbf{Operations}\\\midrule
\endhead
\midrule\endfoot
\bottomrule\endlastfoot
White, $b^3=a^3/\allowbreak{}S_g$, $\gamma_j^2=i\omega\eta_j/\allowbreak{}(\kappa E_j)$ & Gas sphere in a water-saturated shell. $S_g$ is gas saturation, $\kappa$ permeability, $\eta_j$ viscosity, and $E_j$ the diffusion modulus (\citealp{White1975}) & CBRT sets the outer radius. CMPLX, SQRT, and EXPM1 give the pressure response\\
Biot, $z^2=-i\omega a^2\rho_f/\allowbreak{}\eta$, $D=zJ_1(z)/\allowbreak{}[4J_2(z)]$ & Connected pores of scale $a$, one fluid, permeability, tortuosity, and frame moduli (\citealp{Biot1956}) & BJ1J2 gives the dynamic mass correction for P and S waves\\
Squirt flow, $z^2=-3i\omega\eta/\allowbreak{}(K_f\alpha^2)$, $F=-K_f J_2(z)/\allowbreak{}J_0(z)$ & Compliant pores of aspect ratio $\alpha$ connected to stiffer pores, one fluid (\citealp{GurevichEtAl2010}) & BJ2J0 supplies the crack-fluid response for the frame update\\
\end{longtable}\endgroup

Under the $\exp(i\omega t)$ convention, the longitudinal modulus $M^*=K^*+4G^*/3$ has the loss tangent $\mathrm{Im}(M^*)/\mathrm{Re}(M^*)$. In the Biot model, wave speeds are obtained from the coupled dispersion relation. For axial-strain measurements, we instead convert the complex moduli to $E^*$ and evaluate the modulus amplitude, storage modulus, or extensional loss, as appropriate to the measurement (Section 4.1).\par

\subsection{Encoding rock-physics equations and training the generators}

The program representation uses a vocabulary of 246 tokens (\hyperref[tab3]{Table 3}). Input and output declarations specify the available physical quantities and their dimensions, and operators are written in prefix notation with a fixed number of operands. To illustrate this encoding, let $r=V_{fl}/V_{ma}$ and $y=V_P/V_{ma}$ in the Wyllie relation, so that $y=1/(1-\phi+\phi/r)$. The complete token sequence is\par

\begin{quote}\small\raggedright\ttfamily \textless{}bos\textgreater{} \textless{}input\textgreater{} phi \textless{}dimensionless\textgreater{} \textless{}input\textgreater{} r \textless{}dimensionless\textgreater{} \textless{}want\textgreater{} y \textless{}dimensionless\textgreater{} \textless{}sep\textgreater{} \textless{}out\textgreater{} y DIV 1 ADD DIV phi r SUB 1 phi \textless{}end\textgreater{} \textless{}eos\textgreater{}\end{quote}

The 1 immediately following DIV is the numerator, and the two subtrees of ADD represent $\phi/r$ and $1-\phi$. A multi-output program defines shared intermediate quantities using {\small\ttfamily \textless{}let\textgreater{}}. For instance, “{\small\ttfamily \textless{}let\textgreater{}} v0 SUB 1 vcl {\small\ttfamily \textless{}end\textgreater{}}” corresponds to the token IDs [6, 103, 19, 37, 238, 8]. Physical dimensions are encoded as rational exponents of mass, length, and time. Dimensional rules can be imposed during token generation, and the output dimensions are checked again before the program is executed.\par

\begin{table}[!htbp]\centering
\begingroup\small\renewcommand{\arraystretch}{1.14}
\setlength{\tablewidth}{\dimexpr\linewidth-4\tabcolsep\relax}
\caption{Program vocabulary and physical interpretation}\label{tab3}\vspace{3pt}
\begin{tabular}{@{}>{\raggedright\arraybackslash}p{0.2100\tablewidth}>{\raggedright\arraybackslash}p{0.1050\tablewidth}>{\raggedright\arraybackslash}p{0.6850\tablewidth}@{}}\toprule
\textbf{Category} & \textbf{Count} & \textbf{Tokens and use}\\\midrule
Control symbols & 9 & {\small\ttfamily \textless{}input\textgreater{}} and {\small\ttfamily \textless{}want\textgreater{}} declare inputs and outputs, {\small\ttfamily \textless{}let\textgreater{}} defines an intermediate, and {\small\ttfamily \textless{}end\textgreater{}} terminates a statement\\
Dimensions & 9 & Dimensionless, pressure, density, velocity, frequency, inverse length, length, area, and dynamic viscosity\\
Operators & 18 & ADD, DIV, SQRT, POW, complex operations CMPLX, REAL, and IMAG, and Bessel-function ratios\\
Constants & 63 & 1, 4/3, $\pi$, and selected empirical coefficients; 4/3 is a single token\\
Free parameters & 4 & Dimensionless slots p0 to p3; repeated uses of a slot share one value\\
Intermediate references & 64 & v0 to v63 are named in definition order and can be reused across outputs\\
Input and output names & 79 & Task-specific subsets of phi, vcl, k1, kf, rho, vp, freq, and other names\\
\bottomrule\end{tabular}\endgroup
\end{table}

The compact representation has a vocabulary of 73 tokens: six control symbols and operators, 17 target transformations, and 50 physical atoms. Taking slowness as the target, the Wyllie time average is encoded as “S iVp + omphi / Vma + phi / Vfl E”. Some atoms, such as expP[Ps], additionally specify a continuous scale to be fitted. Let $T$ denote the target or an invertible transformation of it, $A_j$ a product or quotient of inputs, and $e_j\in\{0,1\}$. The left-hand coefficient is fixed at one, whereas the right-hand coefficients $c_j$ may have either sign. Each term contains at most one factor of $T$, appearing only in the numerator. The resulting equation can be solved explicitly for $T$:\par

\begin{equation}\label{eq7}
TA_0=\sum_{j=1}^{m}c_jA_jT^{e_j},\qquad T=\frac{\sum_{j:e_j=0}c_jA_j}{A_0-\sum_{j:e_j=1}c_jA_j}.
\end{equation}

For example, “S k + one + phi + phi * k E” yields $k=(a+b\phi)/(1-d\phi)$. At a new sample, the target can therefore be evaluated using only known inputs and the fitted coefficients. Alternative transformations of the target are excluded from the inputs.\par

The two representations are trained on separate corpora. The program corpus comprises 78 entries: 59 scalar or single-output relations from 27 families and 19 composite programs. Swapping the subtrees of ADD and MUL and sampling the entries with prescribed weights produces 1,704 training sequences, including repeated sequences. For each compact-equation task, we exclude the target template from the 101 canonical structures and permute commutative terms and factors in the remaining 100. This procedure yields 708, 686, 709, and 678 sequences for Wyllie, \citet{Pride2005}, DEM, and Eberhart-Phillips, respectively. Physical atoms associated with the excluded target family remain in the vocabulary.\par

Given a prefix $s$, a causal Transformer (\citealp{VaswaniEtAl2017}) generates the sequence $z$ one token at a time. The prefix consists of the input--output declaration for programs and the start symbol S for compact equations. Each network learns separate token and position embeddings. The conditional probability of the generated sequence is\par

\begin{equation}\label{eq8}
p_W(z\mid s)=\prod_{t=1}^{T}p_W(z_t\mid s,z_{<t}).
\end{equation}

Each Transformer layer comprises multihead self-attention, a feed-forward network with GELU activation, pre-layer normalization, and residual connections (\hyperref[tab4]{Table 4}). In the attention equation, $Q$, $K$, and $V$ denote the queries, keys, and values, respectively, $d_h$ is the width of each attention head, and the causal mask $M$ is negative infinity at future positions and zero elsewhere.\par

\begin{equation}\label{eq9}
A=\mathrm{softmax}\left(\frac{QK^{T}}{\sqrt{d_h}}+M\right)V.
\end{equation}

\begin{table}[!htbp]\centering
\begingroup\small\renewcommand{\arraystretch}{1.14}
\setlength{\tablewidth}{\dimexpr\linewidth-4\tabcolsep\relax}
\caption{Network architecture and pretraining settings for the two generators}\label{tab4}\vspace{3pt}
\begin{tabular}{@{}>{\raggedright\arraybackslash}p{0.3800\tablewidth}>{\raggedright\arraybackslash}p{0.3100\tablewidth}>{\raggedright\arraybackslash}p{0.3100\tablewidth}@{}}\toprule
\textbf{Setting} & \textbf{Program} & \textbf{Compact equation}\\\midrule
Vocabulary; context length & 246; 1,024 & 73; 32\\
Trainable parameters & 789,366 & 352,800\\
Layers; heads; width per head & 3; 4; 32 & 3; 4; 24\\
Hidden width; feed-forward width; dropout & 128; 512; 0.05 & 96; 384; 0.10\\
Optimizer; learning rate; epochs & AdamW; 0.0005; 240 & Adam; 0.001; 150\\
Effective batch; precision & Up to 32 sequences, gradients accumulated in groups of 4; FP32 & 64 sequences; FP32\\
Initialization seeds; augmentation seed & 1201--1205; 1200 & 2601--2605 per target; 1200\\
\bottomrule\end{tabular}\endgroup
\end{table}

During teacher-forced training, the loss is evaluated only over the equation body and the end-of-sequence token; padding and program signatures are masked. Let $B$ denote the set of token positions included in the loss. The mean negative log-likelihood is\par

\begin{equation}\label{eq10}
\mathcal{L}(W)=-\frac{1}{|B|}\sum_{(i,t)\in B}\log p_W(z_{it}\mid s_i,z_{i,<t}).
\end{equation}

The five program networks were initialized independently and trained with a weight decay of 0.01 and a gradient norm limit of 1. For each of the four excluded formula templates, we used the same augmented corpus for five independent network initializations. This stage of training uses equation sequences alone, without fitting observations.\par

\subsection{Selecting equations and fitting parameters to observations}

The pretrained network weights are held fixed during the common synthetic experiment. Each of the program-only, compact-equation-only, and mixed candidate pools is allotted 48 sampling attempts; the mixed pool takes the first 24 attempts from each representation. For programs, the sampler restricts the available tokens according to grammar and dimensional rules, samples at a temperature of 0.8, and samples uniformly from the valid tokens with probability 0.03. The program body is limited to 360 tokens. In the compact representation, the available inputs, target, and preceding terms constrain the next token, with a uniform sampling probability of 0.20. Duplicate, incomplete, and nonexecutable sequences all count toward the sampling budget. For a given pair of pretrained networks and a given target, we use the same candidate pool across data seeds and noise levels.\par

For each program, we retain only the operations and intermediate quantities needed to calculate the target. For a compact equation, we solve explicitly for the target and expand the physical atoms, retaining numerical kernels such as DEM and their associated parameters. This puts the outputs of the two representations in common physical quantities and units. Candidates with identical computation graphs, kernels, and parameter bounds are fitted only once. For output $j$, we define the scale $\sigma_j$ as the larger of the training standard deviation and $10^{-8}$. Parameter estimation then minimizes the standardized training residuals over the admissible parameter set $\Theta$:\par

\begin{equation}\label{eq11}
J_F(\theta)=\sum_{n,j}\left[\frac{F_j(x_n;\theta)-y_{nj}}{\sigma_j}\right]^2,\qquad \widehat{\theta}_F=\mathrm{arg\,min}_{\theta\in\Theta}J_F(\theta).
\end{equation}

In the common synthetic experiment, ordinary coefficients are bounded by $[-24,24]$, pore aspect ratios by $[0.035,0.98]$, and the effective-pressure scale by $[0.008,2]$ kbar. We perform bounded nonlinear least-squares optimization from a prescribed initial value and one reproducibly perturbed initial value, with at most 40 evaluations per start, retaining the solution with the lower training cost. We then calculate the normalized mean squared error on independent validation samples using the same $\sigma_j$. The selected model is the one that minimizes the score\par

\begin{equation}\label{eq12}
S(F)=\log_{10}[\mathrm{max}(\mathrm{NMSE}_{\mathrm{val}},10^{-14})]+0.005(L+2d).
\end{equation}

Here $L$ is the number of computation-graph nodes plus a penalty of 8 for each numerical-kernel call, and $d$ is the number of free coefficients. We reject candidates whose outputs have an incorrect shape, contain nonfinite or nonpositive values, or fall outside the prescribed physical ranges. For example, a numerical upper bound of 1.001 is imposed on the dry-to-mineral modulus ratio. After selecting the structure and fitting its coefficients, we evaluate predictions both within and beyond the training domain. In porosity inversion, only the designated depth-dependent unknowns are varied; the remaining frame and fluid parameters retain their fitted values.\par

Consider the noise-free Wyllie data (seed 273, first pair of pretrained weights). The highest-ranked program, “DIV 1 ADD DIV phi r SUB 1 phi”, contains nine nodes and no free coefficient. The highest-ranked compact equation is $1/V_P=a\phi/V_{fl}+b(1-\phi)/V_{ma}$, with both $a$ and $b$ within $10^{-14}$ of one and 19 nodes after normalization. Both achieve an extrapolation $R^2=1$, but the mixed pool selects the shorter program. We distinguish predictive accuracy from structural recovery. A structural match allows permutations of addition or multiplication subtrees and one-to-one renaming of intermediates and parameters. Algebraically equivalent equations can therefore make identical predictions without being counted as structural matches.\par

In a separate experiment, we exclude each target formula template in turn and use the compact-equation generator alone, proposing 300 equations per round over four rounds. Candidates are ranked by their training fit and an extended BIC-type complexity penalty (\citealp{Schwarz1978}; \citealp{ChenChen2008}). The ten highest-ranked equations guide fine-tuning between rounds and may also be modified by deleting terms or substituting related physical terms.\par

\section{Recovery and extrapolation of classical rock-physics models}

\subsection{Recovery of classical relations}

We generated synthetic observations using 78 classical relations and combinations of these relations and selected an equation for each data set. \hyperref[tab5]{Table 5} summarizes the results by physical process for five independent training runs, each evaluated on the same 135 configurations. The top-ranked equation matched the generating program in 664 of 675 trials (98.4\%). For 74 of the 78 programs, the generating structure ranked first in every trial in which it was tested. The frequency-dependent programs for White patchy saturation, Biot viscous flow, and Gurevich squirt flow were recovered in all 60 corresponding trials. The 11 failures involved four relations: five for a two-solid critical-porosity frame, four for one contact-cement relation, and one each for two shear responses of spherical inclusions.\par

\begin{table}[H]\centering
\begingroup\small\renewcommand{\arraystretch}{1.14}
\setlength{\tablewidth}{\dimexpr\linewidth-6\tabcolsep\relax}
\caption{Recovery of programs present in the training corpus across five independent initializations. A first-rank match requires the generating program structure. A given model may be tested at several property or noise settings.}\label{tab5}\vspace{3pt}
\begin{tabular}{@{}>{\raggedright\arraybackslash}p{0.4800\tablewidth}>{\raggedright\arraybackslash}p{0.1200\tablewidth}>{\raggedright\arraybackslash}p{0.2000\tablewidth}>{\raggedright\arraybackslash}p{0.2000\tablewidth}@{}}\toprule
\textbf{Model group and examples} & \textbf{Programs} & \textbf{First-rank matches / trials} & \textbf{Target in first eight / trials}\\\midrule
Basic elastic and petrophysical relations, including Voigt, Reuss, Hill, Wyllie, Gassmann, and Hertz--Mindlin & 59 & 293/295 & 293/295\\
Two-solid stiff-sand, soft-sand, critical-porosity, and Krief frames & 4 & 75/80 & 80/80\\
Partial saturation, frequency limits, contact cement, and P- and S-wave relations sharing a frame & 10 & 196/200 & 196/200\\
White, Biot, and Gurevich frequency-dependent programs & 3 & 60/60 & 60/60\\
Dry and saturated Padé approximations to spherical-pore DEM & 2 & 40/40 & 40/40\\
Total & 78 & 664/675 & 669/675\\
\bottomrule\end{tabular}\endgroup
\end{table}

\hyperref[tab6]{Table 6} compares structural recovery and extrapolation when each of four target templates is excluded from the compact-equation corpus. Five independent initializations were tested at each noise level, with related physical operations retained in the vocabulary. For noise-free data, all five runs recovered the Wyllie time average and the Eberhart--Phillips sandstone velocity equation, and four recovered the differential effective-medium (DEM) relation for pores of aspect ratio 0.15. None returned the canonical \citet{Pride2005} frame equation, although one yielded $1/k=1+5\phi/(1-\phi)$, which is algebraically equivalent to the generating relation $k=(1-\phi)/(1+4\phi)$ for $k=K_d/K_m$. At a noise level of 5\% of the training-response standard deviation, only one run each met the reference extrapolation accuracy for DEM and the sandstone velocity equation.\par

\begin{table}[H]\centering
\begingroup\small\renewcommand{\arraystretch}{1.14}
\setlength{\tablewidth}{\dimexpr\linewidth-6\tabcolsep\relax}
\caption{Structural recovery and extrapolation across five independent runs with each target compact-equation template removed. The two middle columns give the counts without noise and with 5\% noise. Each count is out of five.}\label{tab6}\vspace{3pt}
\begin{tabular}{@{}>{\raggedright\arraybackslash}p{0.2700\tablewidth}>{\raggedright\arraybackslash}p{0.2400\tablewidth}>{\raggedright\arraybackslash}p{0.2500\tablewidth}>{\raggedright\arraybackslash}p{0.2400\tablewidth}@{}}\toprule
\textbf{Target relation} & \textbf{Structural matches (clean / noisy)} & \textbf{Extrapolation passes (clean / noisy)} & \textbf{Median noisy extrapolation $R^2$}\\\midrule
Wyllie time average & 5 / 2 & 5 / 5 & 0.99509\\
Pride dry frame & 0 / 0 & 5 / 5 & 0.99663\\
Spheroidal-pore DEM & 4 / 1 & 5 / 1 & 0.92637\\
Eberhart--Phillips sandstone velocity & 5 / 1 & 5 / 1 & 0.90309\\
\bottomrule\end{tabular}\endgroup
\end{table}

The extrapolation tests in \hyperref[tab6]{Table 6} use 600 new property samples. The reference score $R^2_{\rm ref}$ is obtained by refitting the generating model to the same training data. A selected equation passes the test if $R^2_{\rm ref}\geq0.9$ and $1-R^2_{\rm sel}\leq2\max(1-R^2_{\rm ref},0)+10^{-4}$. Of the 40 trials, 18 returned the target structure and 32 satisfied the extrapolation criterion (20/20 without noise and 12/20 with noise).\par

\subsection{Predictions beyond the fitted property range}

In a separate experiment, training porosities were restricted to 0.02--0.35, with the interval 0.35--0.39 reserved for extrapolation. Each configuration had a budget of 48 proposed equations. The mixed pool met the reference accuracy in 30/30 configurations for Wyllie, 3/30 for spheroidal-pore DEM, 6/30 for Eberhart--Phillips, and 0/30 for Pride. In the Wyllie tests, the fluid-to-matrix velocity ratio was also varied, and the corresponding rational expression was present in the program corpus. For DEM, extrapolation over such a narrow porosity interval provided little information for distinguishing pore shapes. On one noise-free data set, a DEM expression with a shape parameter and a cubic polynomial both achieved extrapolation $R^2$ above 0.9999. Only the DEM expression, however, represents the dependence of frame stiffness on pore shape.\par

\begin{figure}[htbp]\centering

\includegraphics[width=\linewidth,height=.61\textheight,keepaspectratio]{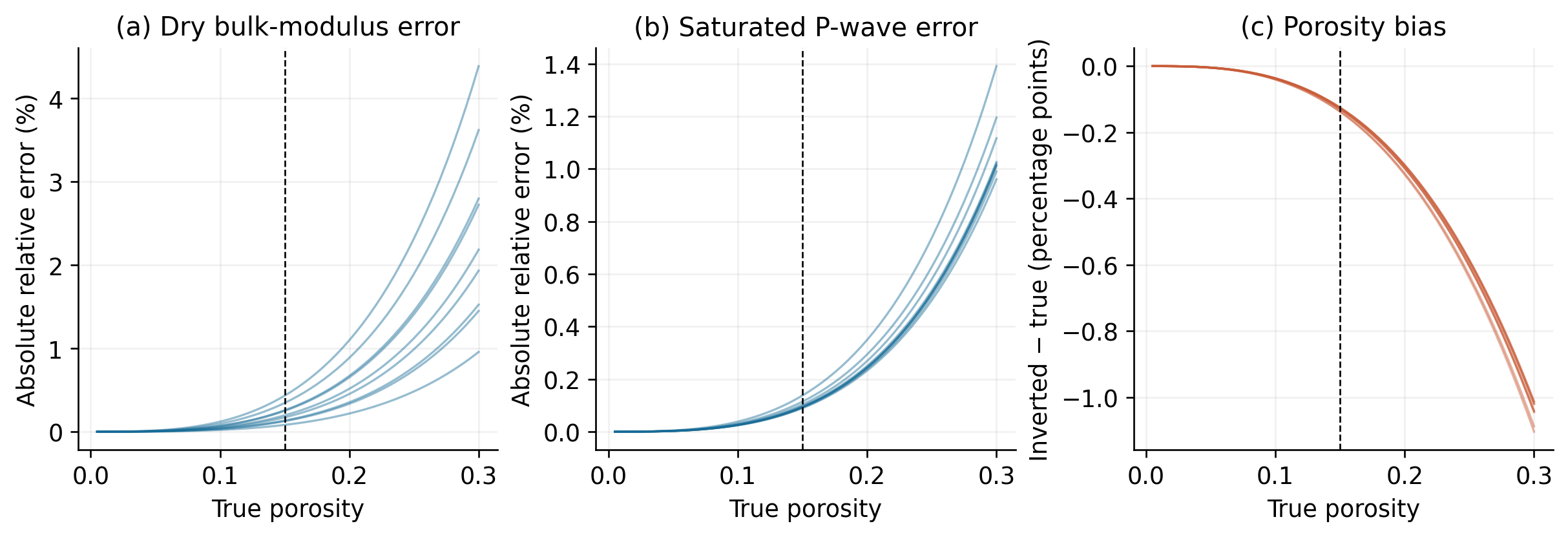}

\caption{Errors of the spherical-pore Padé approximation relative to numerical DEM. The three panels show dry bulk modulus, saturated P-wave velocity, and jointly inverted porosity. Each curve represents a set of mineral moduli. The vertical dashed line marks porosity 0.15.}\label{fig2}

\end{figure}

For spherical dry pores, we compared the explicit Padé approximation with an independently integrated DEM solution (\hyperref[fig2]{Figure 2}). Across nine combinations of mineral moduli, the maximum relative error in saturated P-wave velocity was 0.138\% at porosities up to 0.15, and the largest porosity error in joint inversion of P- and S-wave velocities was 0.138 percentage points. Over the porosity interval 0.15--0.30, these maxima increased to 1.391\% and 1.104 percentage points, respectively.\par

\begin{figure}[H]\centering

\includegraphics[width=\linewidth,height=.61\textheight,keepaspectratio]{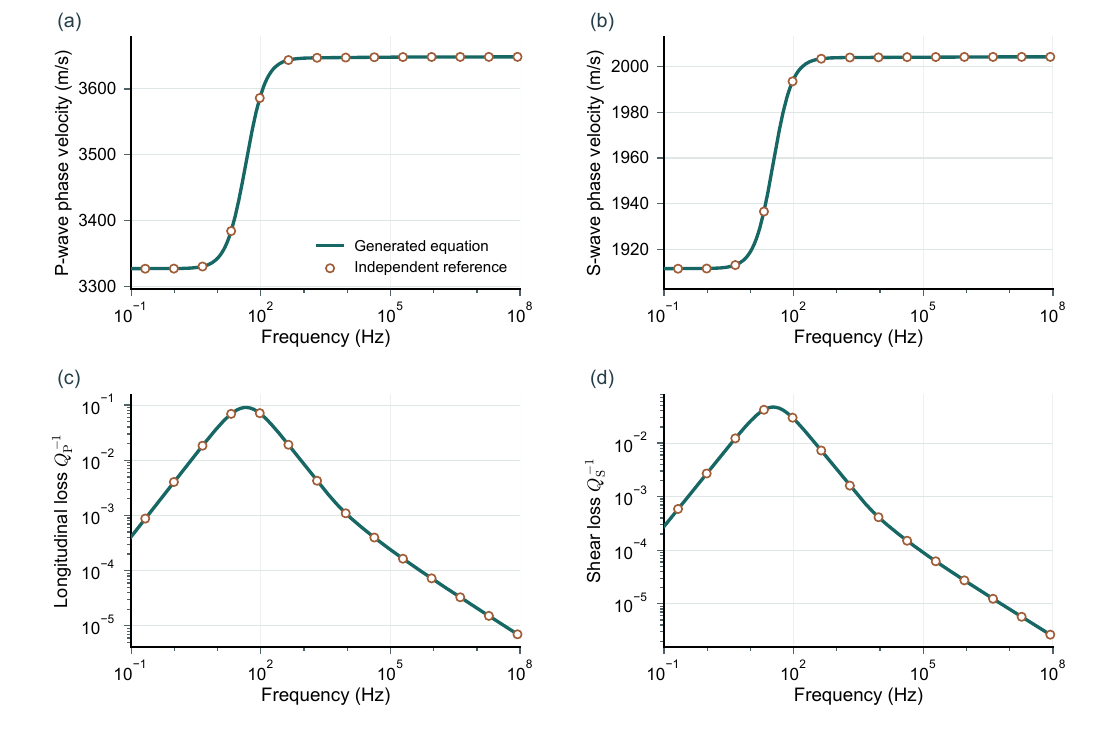}

\caption{P- and S-wave phase velocities and modulus loss for synthetic squirt flow over $10^{-1}$ to $10^8$ Hz. Solid curves show the response of the generated program. Open circles show the independently calculated reference at the indicated frequencies.}\label{fig3}

\end{figure}

For compliant pores connected to stiffer pores, the generated squirt-flow program predicts P- and S-wave phase velocities and the corresponding modulus-loss ratios (\hyperref[fig3]{Figure 3}). At five frequencies, comparison with an independent radial diffusion solution gave a maximum relative difference in mean crack pressure of $3.16\times10^{-6}$. With other properties fixed and 2\% noise added to the outputs, the mean absolute porosity error for 12 new specimens decreased from 0.0844 percentage points using both velocities alone to 0.0552 percentage points when both modulus-loss ratios were included. This improvement pertains to synthetic specimens with a prescribed flow mechanism. We next test the predicted stiffness and loss against laboratory measurements.\par

\section{Laboratory test cases}

\subsection{From complex moduli to extensional loss}

Pressure equilibration between pores affects both the stiffness of a saturated rock and the energy dissipated during a loading cycle (\citealp{GurevichEtAl2010}). In an axial forced-oscillation experiment, the amplitude ratio and phase lag between axial stress and strain are measured. To compare model predictions with these observations, we convert the complex bulk and shear moduli, $K^*$ and $G^*$, to the complex Young's modulus $E^*=E'+iE''$, assuming isotropy. We adopt the convention that $E''>0$ represents loss. The modulus amplitude and extensional loss are then given by\par

\begin{equation}\label{eq13}
E^*=\frac{9K^*G^*}{3K^*+G^*},\qquad |E^*|=\sqrt{(E')^2+(E'')^2},\qquad Q_E^{-1}=\frac{E''}{E'}.
\end{equation}

For a propagating P wave, the relevant modulus is $M^*=K^*+4G^*/3$. The associated loss tangent characterizes a different deformation mode from the axial extension imposed in these experiments. We first apply the extensional observation operator to a generated squirt-flow program and then consider a finite set of frequency-response kernels. The first comparison uses measured modulus amplitudes; the second treats the reported modulus as $E'$ and includes empirical frequency extrapolations for comparison.\par

\subsection{A generated squirt-flow model for sandstone and granite}

The two pairs of local strain measurements on the TS4 tight sandstone studied by \citet{HeEtAl2025} yield 16 curves spanning brine and glycerol saturations, temperatures, pressures, and gauge locations. \citet{PopoolaEtAl2025} report 18 curves for three Stanstead granite specimens with different thermal-crack histories, pore fluids, and confining pressures. We restrict the analysis to the frequency ranges identified as reliable by the authors: 0.2--100 Hz for GR025 and 0.2--400 Hz for GR550 and GR800. The two data sets together comprise 530 frequency records. Measurements at different locations or pressures on the same specimen are not treated as independent specimens.\par

We use the Gurevich-type program selected in the synthetic experiment. In this model, a ratio of complex Bessel functions describes radial diffusion of fluid pressure within a crack. The resulting change in crack compliance modifies the frame moduli, which are then used in fluid substitution and converted to $|E^*|$ and $Q_E^{-1}$. For each curve, six bounded effective parameters were fitted to its training frequencies and held fixed for prediction at the test frequencies. The reported porosity and mineral bulk modulus constrain the calculation. The adjustable parameters account for the frame before and after crack closure, the fluid bulk modulus, the fraction of compliant porosity, and the characteristic rate. Compliant porosity is restricted to 3\% of total porosity.\par

For the interpolation test, both frequency endpoints were included in the training set. Within each group of five interior frequencies, we reserved two distinct positions for validation and testing, respectively. For the high-frequency prediction test, the frequencies were ordered and split into consecutive training, validation, and test bands in approximately 60:20:20 proportions. The fitted parameters were saved for each split before evaluating the test frequencies. \hyperref[tab7]{Table 7} reports errors calculated by pooling squared residuals across test points. The baseline prediction for each curve is the median of its training observations.\par

\begin{table}[htbp]\centering
\begingroup\small\renewcommand{\arraystretch}{1.14}
\setlength{\tablewidth}{\dimexpr\linewidth-8\tabcolsep\relax}
\caption{Test-frequency errors for the generated squirt-flow model. Entries give model / training-median RMSE for each observable}\label{tab7}\vspace{3pt}
\begin{tabular}{@{}>{\raggedright\arraybackslash}p{0.2000\tablewidth}>{\raggedright\arraybackslash}p{0.2300\tablewidth}>{\raggedright\arraybackslash}p{0.1400\tablewidth}>{\raggedright\arraybackslash}p{0.2150\tablewidth}>{\raggedright\arraybackslash}p{0.2150\tablewidth}@{}}\toprule
\textbf{Lithology} & \textbf{Test band} & \textbf{Test points} & \textbf{Modulus amplitude (GPa)} & \textbf{Extensional loss}\\\midrule
Tight sandstone & Interpolation & 36 & 0.641 / 1.613 & 0.01575 / 0.00995\\
Tight sandstone & High frequency & 36 & 1.068 / 4.110 & 0.04195 / 0.03688\\
Granite & Interpolation & 50 & 0.456 / 2.916 & 0.02580 / 0.02238\\
Granite & High frequency & 50 & 1.425 / 5.473 & 0.04506 / 0.03543\\
\bottomrule\end{tabular}\endgroup
\end{table}

The interpolation and high-frequency extrapolation tests for the two rock types yield four groups of pooled test errors (\hyperref[tab7]{Table 7}). The squirt-flow model outperforms the constant baseline for Young's modulus in every group but yields larger errors for extensional loss in all four. For example, in the high-frequency prediction test for tight sandstone, the modulus error decreases from 4.110 to 1.068 GPa, whereas the loss error increases from 0.03688 to 0.04195. At least one parameter reached a bound in all 68 fits. Extending the optimization for the 13 fits that had exhausted their original evaluation budgets had negligible effects on the predictions. For these specimens, reproducing the frequency-dependent increase in stiffness is insufficient to constrain the location and width of the measured loss peak.\par

\subsection{Frequency responses across fluids and pressures}

\citet{YinEtAl2017} investigated a quartz-rich tight sandstone from the deep Xujiahe Formation in northeastern Sichuan, with a porosity of approximately 8.9\% and a helium permeability of $6.3\times10^{-17}$ m\textsuperscript{2}. They obtained low-frequency measurements by forced oscillation and derived the 1 MHz modulus from ultrasonic wave speeds and density. Saturation with brine and glycerol at three temperatures provided four fluid conditions with different viscosities. We used the Young's modulus and extensional loss tabulated in supplementary workbook DS03, checked the frequency coordinates against DS05, and fitted the real part of the complex modulus to the tabulated modulus. We also checked the fluid parameters against Table 2 of \citet{YinEtAl2017}. At each of nine pressures (2, 5, 7, 10, 15, 20, 25, 30, and 35 MPa), we fitted the four fluid curves jointly using two frequency splits, resulting in 18 model-selection problems. We considered six candidate structures: a constant, a single patchy-type kernel (P), a single squirt-type kernel (S), and the two-kernel combinations P+P, P+S, and S+S. Here P and S denote response shapes; selecting one of these shapes does not in itself identify a patch dimension or crack geometry.\par

\begin{equation}\label{eq14}
E^*(f)=E_0+\sum_{j=1}^{J}\Delta E_j R_j(f/f_{c,j};a_j),\qquad J\leq2 .
\end{equation}

The characteristic frequency $f_c$ is defined as the frequency at which the real part of the response reaches the midpoint between its low- and high-frequency limits. The parameter $a$ controls the response shape. Estimates based on the specimen properties place the Biot global-flow transition above the measurement band, so we consider the patchy- and squirt-type responses. At each pressure, we compare models with independently fitted characteristic frequencies for each curve against shared models that constrain the relative shifts of these frequencies. The constant baseline has only one parameter-sharing configuration. Scaling, estimation of residual correlation between adjacent frequencies, parameter fitting, and complexity scoring all use only the training observations. Of the 11 combinations of structure and parameter sharing considered in each selection problem, five to eight yielded finite scores. For interpolation, we withheld the second of every three ordered low-frequency points and included the 1 MHz modulus in training. For extrapolation, we used only frequencies at or below 50 Hz for training and evaluated predictions in the $(50,200]$ Hz band and at 1 MHz separately. Each low-frequency test contains 252 measurements of modulus and 252 of loss. At 1 MHz, 36 modulus measurements and no loss measurements are available.\par

\begin{table}[htbp]\centering
\begingroup\small\renewcommand{\arraystretch}{1.14}
\setlength{\tablewidth}{\dimexpr\linewidth-6\tabcolsep\relax}
\caption{Test errors for the tight sandstone of \citet{YinEtAl2017}. Modulus RMSE is in GPa for $E'$. Extensional loss is dimensionless}\label{tab8}\vspace{3pt}
\begin{tabular}{@{}>{\raggedright\arraybackslash}p{0.3100\tablewidth}>{\raggedright\arraybackslash}p{0.2300\tablewidth}>{\raggedright\arraybackslash}p{0.2300\tablewidth}>{\raggedright\arraybackslash}p{0.2300\tablewidth}@{}}\toprule
\textbf{Test and observable} & \textbf{Response kernel} & \textbf{Training mean} & \textbf{Linear in log frequency}\\\midrule
Interpolation, modulus & 0.22376 & 0.34472 & 0.21038\\
Interpolation, loss & 0.00121 & 0.00388 & 0.00192\\
50--200 Hz extrapolation, modulus & 0.35892 & 0.55058 & 0.27823\\
50--200 Hz extrapolation, loss & 0.00468 & 0.00669 & 0.00541\\
1 MHz extrapolation, modulus & 1.401 & 1.418 & 2.425\\
\bottomrule\end{tabular}\endgroup
\end{table}

\begin{figure}[!htbp]\centering

\includegraphics[width=\linewidth,height=.68\textheight,keepaspectratio]{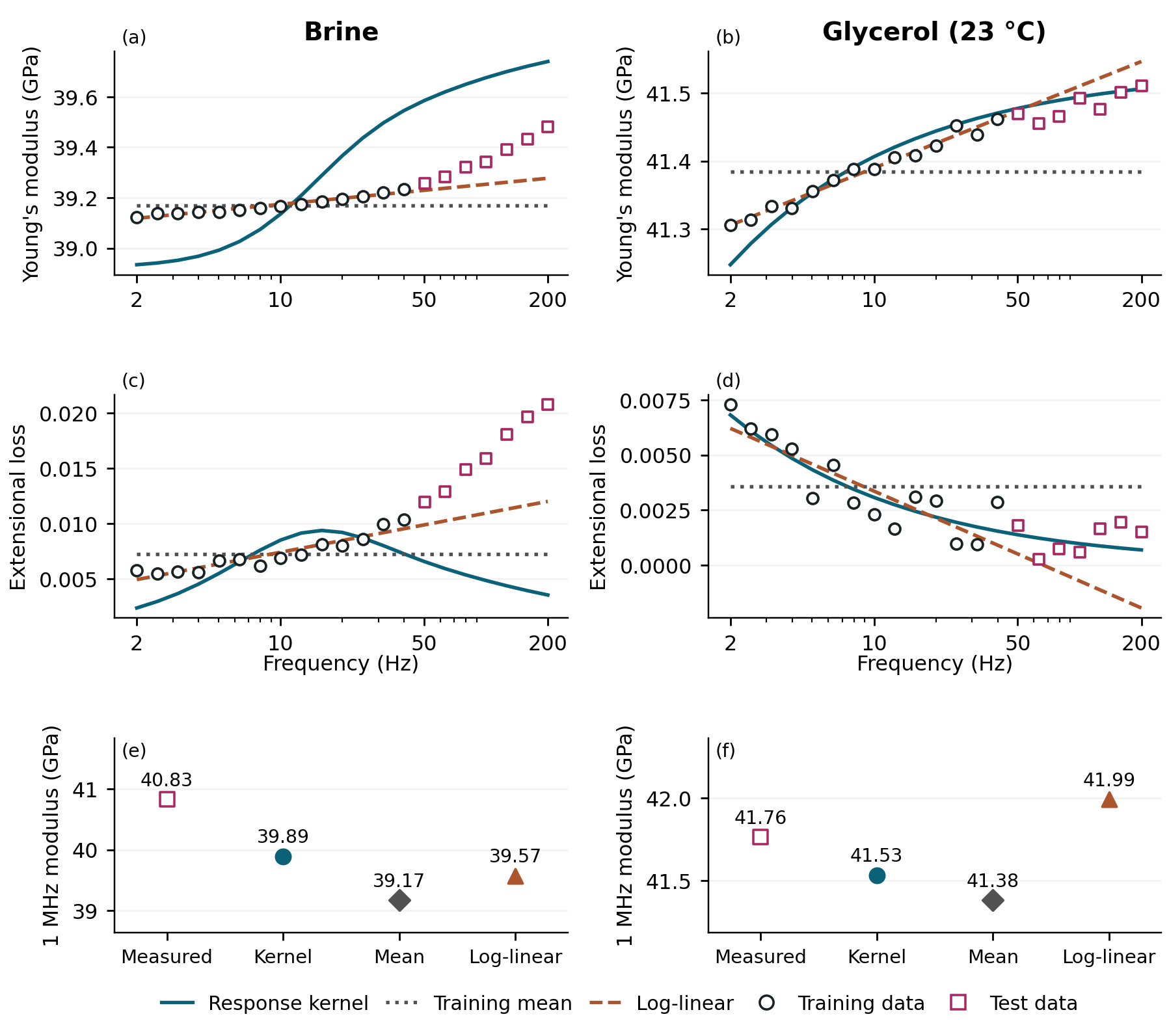}

\caption{Measurements and predictions for tight sandstone at 15 MPa, saturated with brine (left) or glycerol at 23 \ensuremath{^\circ}C (right). The top two rows show Young's modulus and extensional loss at 2--200 Hz. Circles and squares distinguish training and test observations. The bottom row shows the measured 1 MHz modulus and three predictions in GPa. No intermediate observations connect 200 Hz to 1 MHz, and only modulus was measured at 1 MHz.}\label{fig4}

\end{figure}

The improvement in the pooled loss error in \hyperref[tab8]{Table 8} is attributable mainly to the glycerol-saturated cases. For brine alone, the 50--200 Hz loss RMSE is 0.00846 for the response kernel, 0.00808 for the constant baseline, and 0.00455 for the log-linear fit. A simple log-frequency trend also yields the lowest modulus error in both low-frequency tests. The ultrasonic frequency is almost four orders of magnitude above 200 Hz. At 15 MPa, the measured 1 MHz moduli for brine and 23 \ensuremath{^\circ}C glycerol are 40.83 and 41.76 GPa, compared with kernel predictions of 39.89 and 41.53 GPa, respectively (\hyperref[fig4]{Figure 4}). The intervening frequency response remains poorly constrained, and the pooled ultrasonic modulus errors of the kernel and the constant baseline are similar. These tests assess prediction at new frequencies within the same experiments; transfer to other specimens or prediction of field-scale P-wave attenuation would require additional observations at the relevant scale.\par

\section{Lithology-sensitive velocity relations and porosity inversion at Decatur}

\subsection{Geological setting, observations, and well allocation}

The Illinois Basin--Decatur Project (IBDP) injected CO\textsubscript{2} into the lower Mt. Simon Sandstone beneath the Eau Claire seal (\citealp{Finley2014}). For the pre-injection, brine-saturated state, \citet{LiuEtAl2024} calibrated a sandstone model using logs from CCS1 and CCS2 and evaluated it at VW1 and VW2. We adopt the same well allocation to investigate two questions relevant to reservoir characterization: in which intervals between the seal and the lower reservoir does a transferable velocity relation require lithological information, and can a rock-physics model selected at the training wells recover porosity from acoustic impedance at the test wells?\par

The common window for comparing forward predictions and inversions spans two-way traveltimes of 0.70--1.10 s. P- and S-wave velocities are obtained as the reciprocals of the compressional and shear slowness logs (DT and DTS), respectively. Bulk density is taken from RHOB, and PHIT from version 2 of the public data set (\citealp{Liu2024}) serves as the total-porosity reference. We define the gamma-ray proxy $c=\min[1,\max(0,(\mathrm{GR}-20)/200)]$, with GR in API units, as the mixing fraction of the nominally softer endmember. Both PHIT and $c$ are inputs to the forward velocity models. In the inverse problem, PHIT is used only to identify samples within the prescribed evaluation range and to score the porosity estimates; it does not enter the objective at each depth. Interpreting $c$ as a solid clay fraction would require a lithology-specific interpretation of the logs.\par

At the native sampling interval, we retained records with complete DT, DTS, RHOB, GR, and PHIT logs, positive velocities and density, $0\leq\phi\leq0.35$, and an assigned reference zone. These criteria yield 4,169 and 3,834 samples at training wells CCS1 and CCS2, and 3,990 and 3,760 at test wells VW1 and VW2. The three zones were obtained from the authors' endmember-modulus volume. The corresponding reference endmembers follow the Mt. Simon E, D, and A--C parameter groups in Table 3 of \citet{LiuEtAl2024}. The time window also includes parts of adjacent formations. We retain the supplied zone assignments at the test wells. Because neighboring depth samples are correlated, the two test wells, rather than individual log samples, are the units of field replication.\par

\subsection{Which zones require lithology in the velocity equation?}

For direct velocity-equation discovery, we used all complete native log records within the same reference zones without applying the 0.35 porosity cutoff. The resulting sample counts for CCS1, CCS2, VW1, and VW2 are 4,171, 3,834, 3,990, and 3,762, respectively. The four additional records (two in CCS1 and two in VW2) all belong to the lower zone. We generated equations separately for each zone and wave mode, using either $\phi$ alone or $(\phi,c)$ as inputs. The coefficients were fitted at CCS1 and evaluated at CCS2, and vice versa. Predictions from both transfer directions were pooled to calculate the $R^2$ score for each candidate. For equations with similar predictive accuracy, preference was given to fewer terms and then to a higher corpus prior. Three independent seeds were used for data augmentation, network initialization, and candidate sampling. The selected equations and their coefficients were fixed before evaluating the velocity trends and absolute errors at VW1 and VW2.\par

For upper-zone P-wave velocity, all three seeds selected the same equation when both input variables were available. At fixed porosity, increasing $c$ from 0.2 to 0.6 decreases the predicted $V_P$ by approximately 0.54 km/s. With porosity as the sole input, all three seeds selected $5.768(1-\phi)^2$, with a pooled cross-well $R^2$ of 0.055. Including $c$ increased this score to 0.594 and reduced the test-well RMSEs from 463 and 476 m/s to 313 and 278 m/s at VW1 and VW2, respectively. The selected upper-zone P-wave and lower-zone S-wave equations are given below, with velocities in km/s:\par

\begin{equation}\label{eq15}
V_{P,\mathrm{upper}}=6.426(1-\phi)^2-1.341c,\qquad V_{S,\mathrm{lower}}=3.428(1-\phi)^2
\end{equation}

\begin{figure}[htbp]\centering

\includegraphics[width=\linewidth,height=.68\textheight,keepaspectratio]{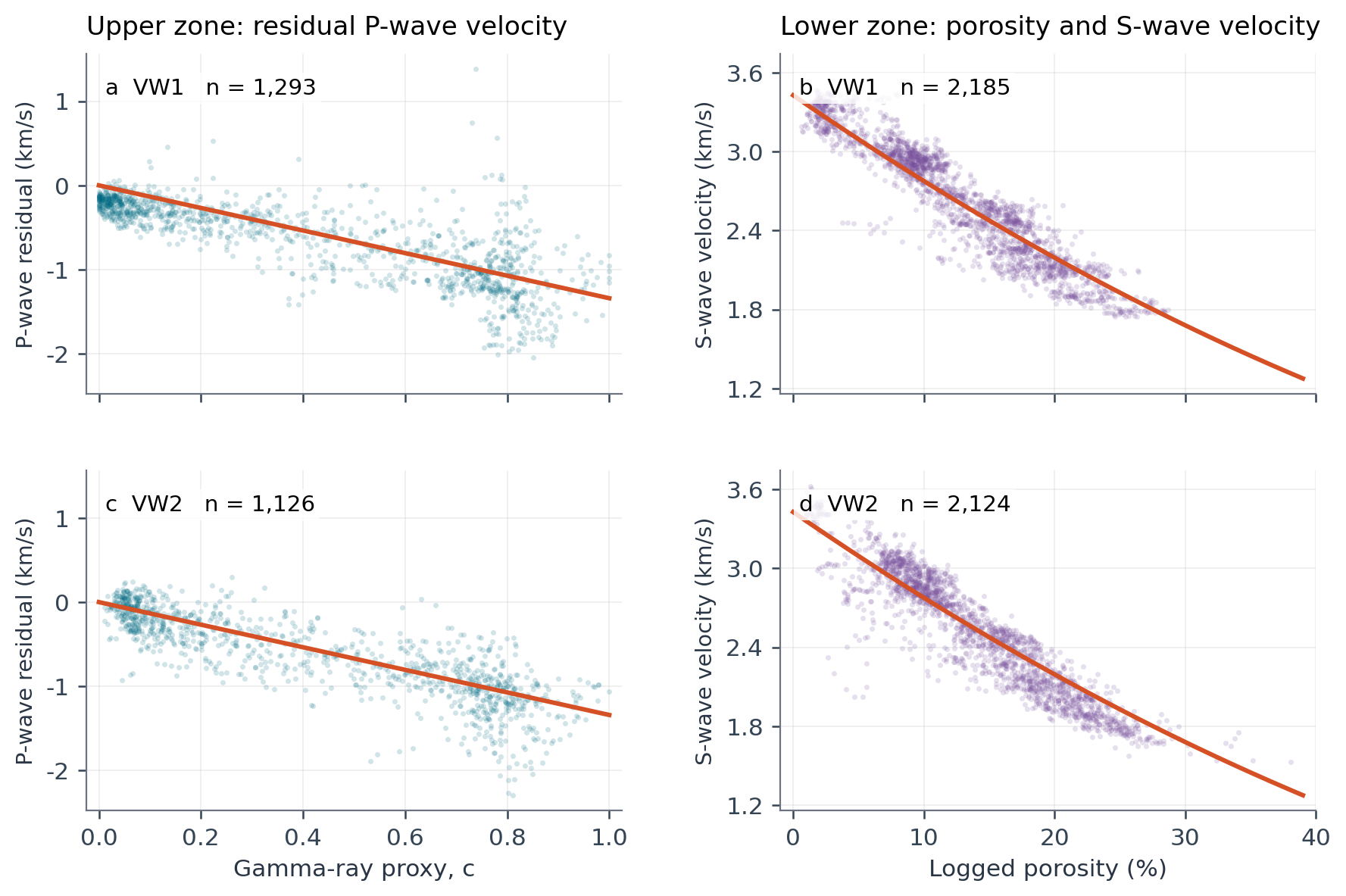}

\caption{Test-well evidence for the selected velocity terms. Left, upper-zone observed $V_P$ after subtracting $6.426(1-\phi)^2$, plotted against $c$. The orange line is $-1.341c$. Right, observed lower-zone $V_S$ versus PHIT, with $3.428(1-\phi)^2$ in orange. All available records from the indicated zones are shown. Both test wells use the same training-well coefficients. Reported correlations and RMSEs refer to the full velocities.}\label{fig5}

\end{figure}

The upper-zone P-wave residual varies systematically with the gamma-ray proxy at both test wells (\hyperref[fig5]{Figure 5}). In the lower zone, all three seeds selected an S-wave model containing only the porosity term, even when $c$ was available. Its reciprocal training-well prediction score is $R^2=0.698$. At VW1 and VW2, the correlations are 0.943 and 0.930, with RMSEs of 152 and 171 m/s, respectively. The lower-zone P-wave equations varied among seeds, although their porosity-only cross-well $R^2$ values occupied the narrow range 0.848--0.863. These results suggest that dependence on a particular variable can be more reproducible than the precise functional form. In the upper zone, three distinct functions of $c$ captured the S-wave trends at both test wells. By contrast, the middle-zone cross-well S-wave $R^2$ ranged from $-1.167$ to $-1.067$, even when $c$ was included. The available logs thus do not support a transferable middle-zone shear-velocity relation.\par

In a separate comparison, we evaluated ten prescribed dry-frame families. The upper-zone contact-cement model scored 0.384 when $c$ was included and $-0.060$ without it. Applying the predefined preference for simpler models with similar scores led to the selection of a Kuster--Toksöz model with $c$ (0.330). In the lower zone, a single-endmember Krief model with $K_0=39.5$ GPa and $G_0=27.0$ GPa achieved a score of 0.772. Allowing separate high- and low-GR endmembers increased the score only marginally, to 0.781. The family scores are averages of $R^2$ across both velocities and both transfer directions, whereas the direct velocity equations above use a pooled score for a single wave mode. Despite these differences in scoring, both comparisons indicate the importance of a compositional term in the upper zone and the dominant dependence on porosity in the lower zone.\par

\subsection{Mineralogical context for the effective endmembers}

\begin{figure}[htbp]\centering

\includegraphics[width=\linewidth,height=.68\textheight,keepaspectratio]{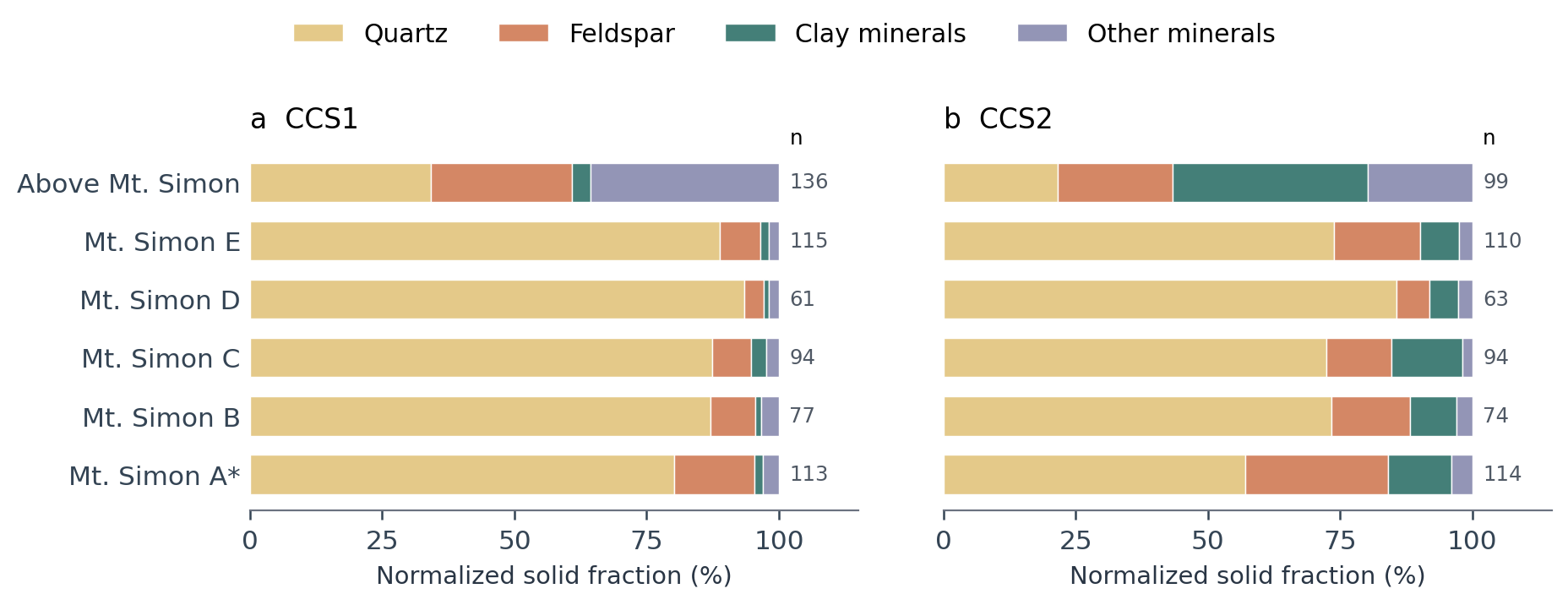}

\caption{ELAN solid mineral fractions grouped by Petrel formation tops in the two training wells. Each bar gives the arithmetic mean over all eligible depth-matched samples in that interval. Counts appear to the right. The first bar covers the available logs above the Mt. Simon top. A* extends from the Mt. Simon A-upper top to the Argenta top. Other minerals include carbonates, anhydrite, and iron-bearing minerals. The logs and tops provide a retrospective geological comparison.}\label{fig6}

\end{figure}

The upper-zone gamma-ray term may reflect lithological contrasts between the seal and sandstone, variations in clay content within individual units, or the presence of potassium-bearing feldspar. According to the Petrel formation tops, 587 of 1,293 upper-zone samples at VW1 and 470 of 1,126 at VW2 lie above the Mt. Simon top. In the lower zone, 450 of 2,185 samples (20.6\%) and 296 of 2,124 (13.9\%) lie below the Argenta top. The lower-zone equation thus also describes beds beneath the Mt. Simon reservoir. We used the same formation tops to group the training-well ELAN mineral interpretations by measured depth. The formation tops and CCS1 mineral interpretation are from \citet{SINTEF2022}, and the CCS2 interpretation is from the SMART-II repository of \citet{BondarenkoEtAl2026}. At CCS1 and CCS2, respectively, the mean quartz fractions of normalized solid volume are 34.3\% and 21.6\% above the Mt. Simon top, 88.7\% and 73.9\% in unit E, and 93.5\% and 85.7\% in D (\hyperref[fig6]{Figure 6}). From D to A, mean feldspar content increases from 3.6\% to 15.1\% at CCS1 and from 6.3\% to 27.1\% at CCS2. The persistent lower-zone velocity--porosity trend is therefore compatible with substantial variations in feldspar content.\par

To assess whether the fitted effective moduli can be attributed to a particular mineral, we considered a separate sandstone window of 0.82--1.04 s. Two-way traveltimes of 0.86 and 0.90 s were used as approximate boundaries of the E, D, and A--C intervals. We tested three frame relations: a linear critical-porosity model, a modified upper Hashin--Shtrikman bound, and a Krief model, each with either fixed quartz moduli or fitted zero-porosity bulk and shear moduli. All models used Gassmann substitution with a brine bulk modulus of 3.0 GPa and measured density for conversion from moduli to velocities. In A--C, the Krief frame with fixed quartz moduli gave a mean reciprocal-transfer $R^2$ of $-1.575$ for the two velocities. Fitting $K_0=37.5$ GPa and $G_0=27.5$ GPa increased this score to 0.778. The P- and S-wave test $R^2$ values were 0.77 and 0.83 at VW1 and 0.59 and 0.77 at VW2, respectively. Reference $(K,G)$ values are $(36.6,45.0)$ GPa for quartz and $(46.8,27.3)$ GPa for orthoclase. Extrapolation of the A--C training-well density--porosity relation to zero porosity yielded a density of 2,659 kg/m\textsuperscript{3}. The estimated bulk modulus and density are close to those of quartz, whereas the shear modulus is closer to that of orthoclase. These effective stiffnesses may reflect the combined effects of mineral mixtures and grain contacts.\par

In E and D, even the best of the three frame models with fitted endmembers yielded cross-well scores of $-0.992$ and $-0.659$, respectively. In a further test, we subdivided the upper zone of the reference-modulus volume at 0.82 s. The best contact-cement model for the interval between this boundary and the top of the middle zone scored $-0.539$. Subdividing a zone may improve a local fit without making the relation transferable across wells. The lower Mt. Simon contains high-quality reservoir beds (\citealp{LeetaruFreiburg2014}), with several depositional and diagenetic units distinguished by core and facies studies (\citealp{FreiburgEtAl2014}). Petrography, grain-size separation, and X-ray diffraction at this site suggest that diagenetic illite grain coatings can inhibit quartz cementation in lower Mt. Simon sandstones (\citealp{FreiburgEtAl2022}). The persistent shear velocity--porosity relation is consistent with such pore preservation, although sonic logs alone cannot identify the coatings, successive cement generations, or individual mineral fractions. Our field results concern the dependence of velocity on rock properties within zones whose boundaries are specified independently.\par

\subsection{Selection and calibration of velocity models at the training wells}

We evaluated models of mineral mixing, dry-frame elasticity, and fluid substitution against the P- and S-wave velocity logs at CCS1 and CCS2. Within each well and zone, the samples were ordered by depth and divided into blocks of 50 samples, with one block in five reserved for structure selection. The program pool comprised 32 programs in their archived generation order. The compact-equation pool comprised 32 pairs of dry bulk- and shear-modulus equations generated separately and paired by rank. The mixed pool used the first 16 candidates from each. Programs calculate density and wave speeds directly, whereas the compact equations are evaluated using common mineral mixing, fluid-substitution, and density relations to obtain velocities. Only P- and S-wave velocity residuals at the training wells were used for parameter estimation and candidate selection. The selected structures were then refitted to both training wells and checked to ensure that they could be evaluated throughout the porosity inversion domain. Their structures and parameters were fixed before testing at VW1 and VW2, providing a retrospective test on separate wells.\par

For the global fit, both the program-only and mixed pools selected a model combining a two-endmember mineral mixture, a Krief dry frame, and Gassmann fluid substitution. The effective mineral bulk and shear moduli are calculated using the Voigt--Reuss--Hill average of the two solid constituents. In the following equations, $M$ denotes either modulus, subscript $m$ denotes the solid mixture, subscript $d$ denotes the dry frame, and $K_s$ denotes the saturated bulk modulus. Following the public reference implementation, we use $x=\phi+0.001$. The two solid densities are 2.65 and 2.62 g/cm\textsuperscript{3}. The brine density and bulk modulus are 1.03 g/cm\textsuperscript{3} and 2.5 GPa, respectively.\par

\begin{equation}\label{eq16}
M_m=\frac{1}{2}\left[(1-c)M_1+cM_2+\frac{1}{(1-c)/M_1+c/M_2}\right]
\end{equation}

\begin{equation}\label{eq17}
h=(1-x)^{b/(1-x)},\quad K_d=K_m h,\quad G_d=G_m h
\end{equation}

\begin{equation}\label{eq18}
K_s=K_d+\frac{(1-K_d/K_m)^2}{x/K_f+(1-x)/K_m-K_d/K_m^2}
\end{equation}

\begin{equation}\label{eq19}
\rho=(1-x)\left[(1-c)\rho_1+c\rho_2\right]+x\rho_f
\end{equation}

\begin{equation}\label{eq20}
V_P=\sqrt{\frac{K_s+4G_d/3}{\rho}},\quad V_S=\sqrt{\frac{G_d}{\rho}}
\end{equation}

The globally selected model uses the reference endmember moduli in each zone and a common fitted frame exponent $b=3.37956$. When model selection is performed separately for each zone, the upper zone favors a linear stiffness factor $h=1-x/(0.4a)$ with $a=1.06441$. The middle and lower zones retain the Krief factor with exponents 3.69449 and 3.63310, respectively. Each relation can be evaluated at a trial porosity to compute acoustic impedance. The program-only and mixed pools yield identical programs and fitted parameters for these wells, and therefore identical predictions.\par

We compared the generated structures with three variants of a prescribed stiff-sand model. The reference model interpolates the dry moduli between the mineral mixture at zero porosity and Hertz--Mindlin contacts at a critical porosity of 0.4 and a coordination number of 7. It uses the zero shear-slip-factor branch and the pressure approximation adopted in the reference code, $P_e=0.0305t$ GPa, where $t$ is the two-way traveltime in seconds. Velocities are calculated using the same fluid-substitution relation. The variants use the original zonal endmembers, a single set of endmembers calibrated globally, or three sets calibrated separately by zone (\hyperref[tab9]{Table 9}). Each set comprises four effective solid moduli, with bounds of 20--100 GPa for bulk modulus and 5--55 GPa for shear modulus.\par

\begin{table}[htbp]\centering
\begingroup\small\renewcommand{\arraystretch}{1.14}
\setlength{\tablewidth}{\dimexpr\linewidth-8\tabcolsep\relax}
\caption{Effective endmember moduli of the stiff-sand family in GPa. Arrows run from the zonal reference to the training-well estimate}\label{tab9}\vspace{3pt}
\begin{tabular}{@{}>{\raggedright\arraybackslash}p{0.3000\tablewidth}>{\raggedright\arraybackslash}p{0.1750\tablewidth}>{\raggedright\arraybackslash}p{0.1750\tablewidth}>{\raggedright\arraybackslash}p{0.1750\tablewidth}>{\raggedright\arraybackslash}p{0.1750\tablewidth}@{}}\toprule
\textbf{Calibration} & \textbf{Stiff $K_1$} & \textbf{Stiff $G_1$} & \textbf{Soft $K_2$} & \textbf{Soft $G_2$}\\\midrule
Global fit & 46.59 & 37.15 & 40.27 & 17.61\\
Upper zone & 45 \ensuremath{\to} 57.74 & 42 \ensuremath{\to} 36.78 & 21 \ensuremath{\to} 37.56 & 7 \ensuremath{\to} 17.07\\
Middle zone & 42 \ensuremath{\to} 41.80 & 40 \ensuremath{\to} 35.48 & 21 \ensuremath{\to} 24.04 & 7 \ensuremath{\to} 32.60\\
Lower zone & 45 \ensuremath{\to} 42.36 & 44 \ensuremath{\to} 36.17 & 27 \ensuremath{\to} 44.47 & 12 \ensuremath{\to} 19.98\\
\bottomrule\end{tabular}\endgroup
\end{table}

In the lower zone, the fitted bulk modulus of the nominally softer constituent slightly exceeds that of the stiffer constituent. Bounds were imposed on individual moduli without prescribing an ordering between endmembers. The fitted values depend on the assumed dry frame, gamma-ray proxy, and mixing law. They may account for variations in cementation and minerals not explicitly represented in the model, as well as inaccuracies in the assumed frame.\par

\subsection{Velocity prediction and acoustic-impedance inversion in the common window}

At each log sample, the observed acoustic impedance was calculated as $I_o=V_{P,\mathrm{obs}}\,\mathrm{RHOB}$. Given $c$, the zone assignment, and pressure, we evaluated the fitted velocity and density relations at 701 trial porosities between 0 and 0.35, at intervals of 0.0005. The porosity minimizing the absolute impedance residual was selected and compared with PHIT. This experiment tests porosity inversion from borehole-scale elastic observations. Application to impedance obtained from seismic inversion would additionally depend on seismic bandwidth, vertical resolution, and the availability of zonal and lithological information between wells.\par

\begin{table}[htbp]\centering
\begingroup\small\renewcommand{\arraystretch}{1.14}
\setlength{\tablewidth}{\dimexpr\linewidth-6\tabcolsep\relax}
\caption{Pointwise RMSE at VW1 / VW2 in the common window. Velocity errors are in m/s and porosity errors in percentage points}\label{tab10}\vspace{3pt}
\begin{tabular}{@{}>{\raggedright\arraybackslash}p{0.3100\tablewidth}>{\raggedright\arraybackslash}p{0.2300\tablewidth}>{\raggedright\arraybackslash}p{0.2300\tablewidth}>{\raggedright\arraybackslash}p{0.2300\tablewidth}@{}}\toprule
\textbf{Structure and calibration} & \textbf{$V_P$} & \textbf{$V_S$} & \textbf{Porosity}\\\midrule
Stiff sand, reference endmembers & 575 / 478 & 346 / 306 & 3.65 / 3.70\\
Stiff sand, global endmembers & 307 / 266 & 223 / 175 & 2.01 / 2.23\\
Stiff sand, zonal endmembers & 280 / 265 & 203 / 175 & 1.93 / 2.17\\
Program or mixed, global selection & 546 / 438 & 337 / 290 & 3.66 / 3.51\\
Compact formula, global selection & 588 / 468 & 365 / 324 & 4.04 / 4.07\\
Program or mixed, zonal selection & 533 / 421 & 324 / 257 & 3.84 / 3.58\\
Compact formula, zonal selection & 581 / 447 & 330 / 270 & 5.17 / 4.83\\
\bottomrule\end{tabular}\endgroup
\end{table}

\begin{figure}[H]\centering

\includegraphics[width=\linewidth,height=.68\textheight,keepaspectratio]{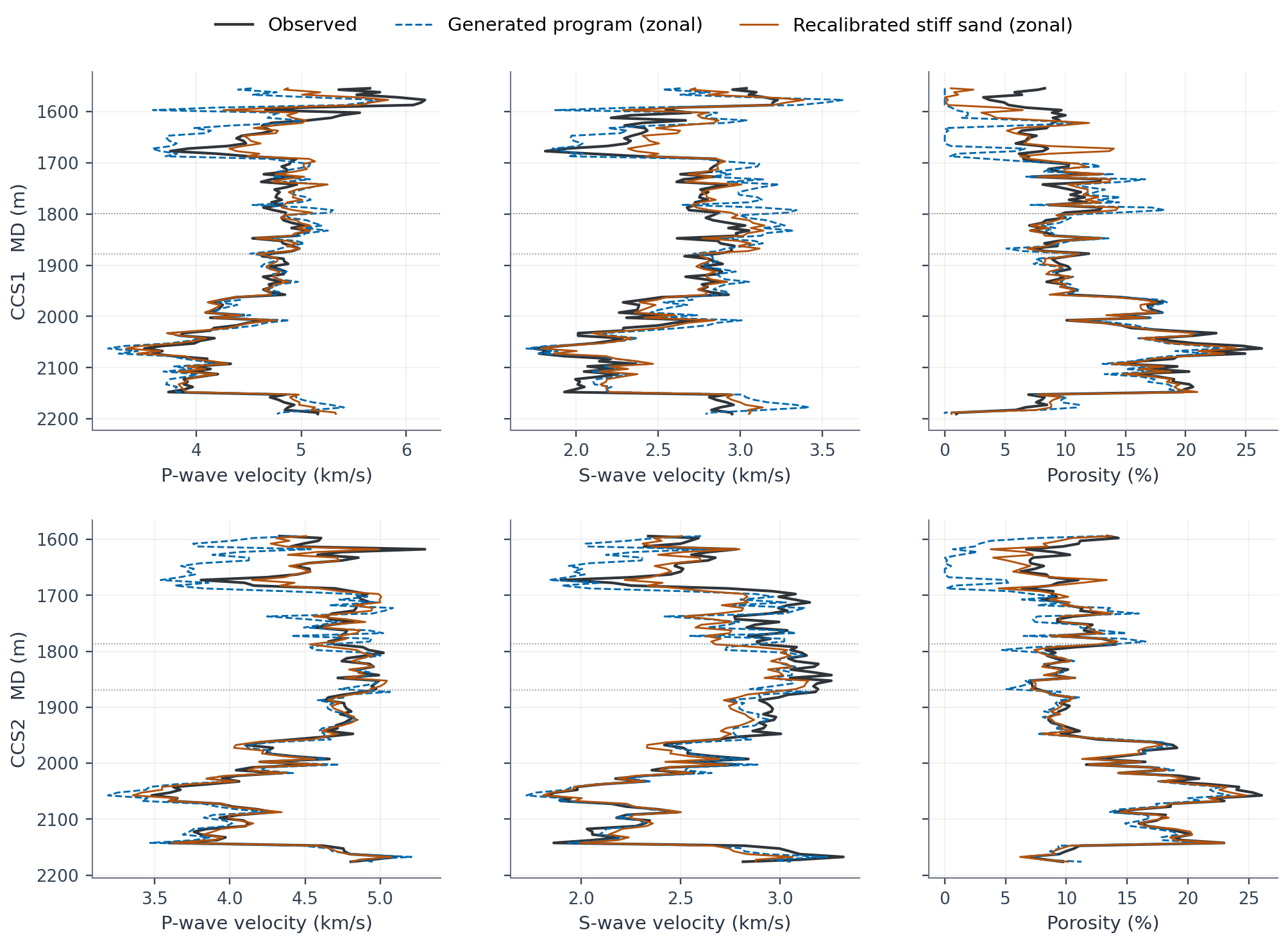}

\caption{Velocity and porosity profiles at training wells CCS1 and CCS2. Forward velocities use PHIT and the gamma-ray proxy. Porosity is estimated from log acoustic impedance. Blue dashed curves show the zonal generated program and brown curves the recalibrated zonal stiff-sand model. Horizontal dotted lines mark reference-zone boundaries. Curves show means over 5 m measured-depth bins. Errors are calculated at native sampling.}\label{fig7}

\end{figure}

For the zonally calibrated stiff-sand model, the training-well RMSEs at CCS1 and CCS2 were 285 and 182 m/s for $V_P$, 230 and 192 m/s for $V_S$, and 2.56 and 1.74 percentage points for porosity, respectively (\hyperref[fig7]{Figure 7}).\par

\begin{figure}[H]\centering

\includegraphics[width=\linewidth,height=.68\textheight,keepaspectratio]{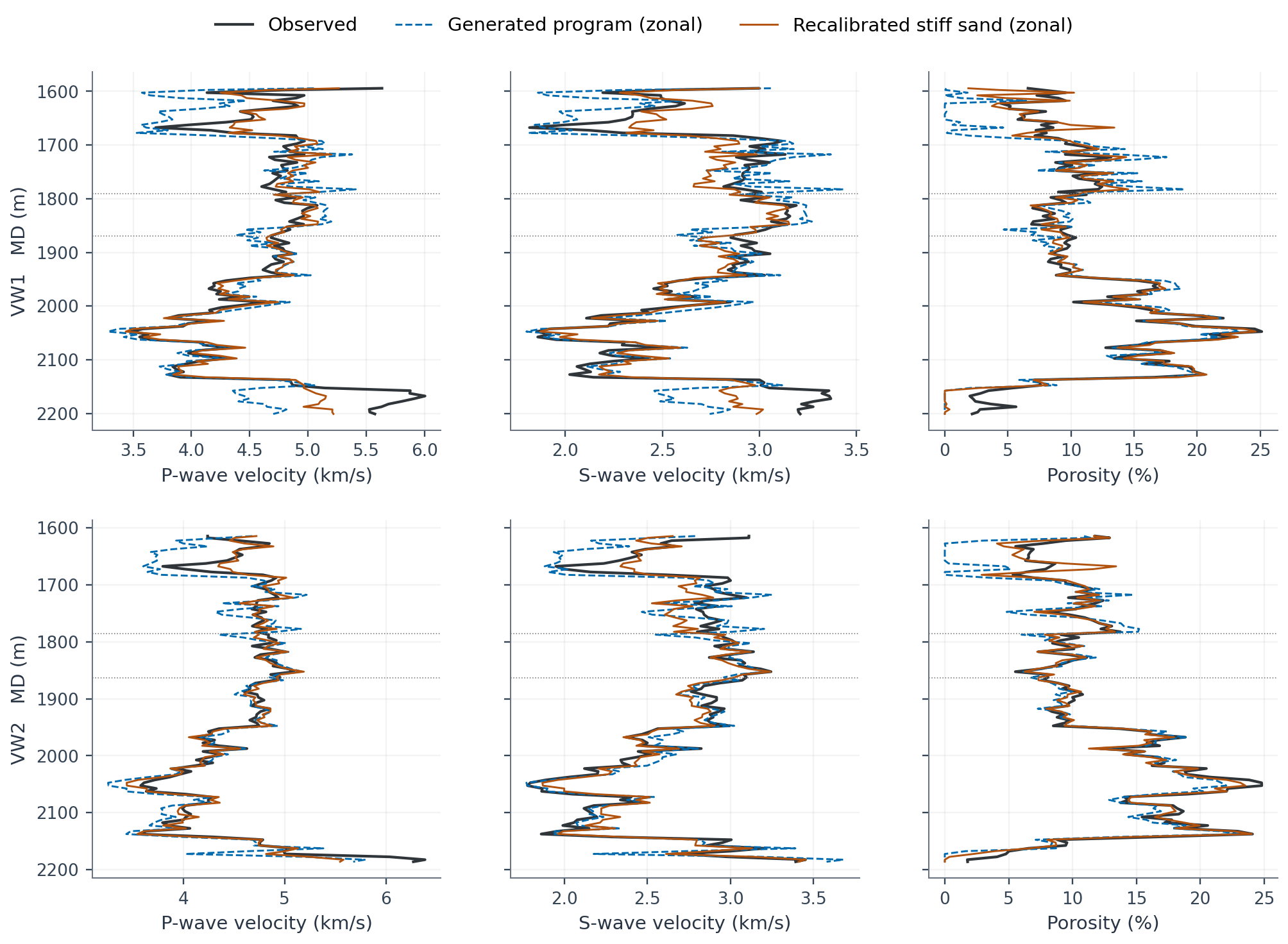}

\caption{Velocity and porosity profiles at test wells VW1 and VW2. All model structures and parameters were fixed from the training wells. Colors, line styles, and depth bins follow \hyperref[fig7]{Figure 7}. The reference curve for porosity is the PHIT log.}\label{fig8}

\end{figure}

At the test wells (\hyperref[fig8]{Figure 8}), calibration of a single global set of endmembers accounts for most of the improvement in P-wave velocity predicted by the stiff-sand model. Zonal calibration further reduces the RMSE from 307 to 280 m/s at VW1 and from 266 to 265 m/s at VW2. Allowing the generated program structure to vary by zone reduces the $V_P$ RMSE at VW1 from 546 to 533 m/s, but increases the porosity RMSE from 3.66 to 3.84 percentage points. Pointwise errors for all comparisons are reported in \hyperref[tab10]{Table 10}.\par

The accuracy of porosity inversion depends on the slope and bias of the impedance--porosity relation, as well as the range of impedance it can reproduce. With the zonally selected generated program, 893 of 3,990 porosity estimates at VW1 and 621 of 3,760 at VW2 reach a search bound. The corresponding counts for the zonally calibrated stiff-sand model are 314 and 87. Thus, even a broader choice of dry-frame relations may not overcome the limitations imposed by the prescribed solid endmembers on the attainable impedance range.\par

\subsection{Estimating porosity and clay-related quantities from elastic data}

In a separate program experiment with a previously fixed setup, we allowed both the endmember moduli and the frame exponent to vary during calibration. The first eligible record in each 1 m measured-depth interval was retained. Ninety-six program draws yielded nine distinct candidates. At the training wells, depth blocks of 20 m with 1 m buffers yielded 884 samples for fitting and 216 for model selection. The selected Krief frame uses unshifted $\phi$, with fitted $K_1$, $G_1$, $K_2$, and $G_2$ of 44.08, 34.12, 35.00, and 16.47 GPa and $b=3.29341$. The fitted value of $K_2$ reached its upper bound. For the 609 samples at VW1 and 575 at VW2, the forward prediction RMSEs were 339 and 279 m/s for $V_P$ and 225 and 174 m/s for $V_S$, respectively.\par

We then withheld both PHIT and GR from the inverse problem and estimated $\phi$ and $c$ jointly at the same test samples. Inversion from velocities alone gave porosity MAEs of 2.83 and 4.22 percentage points. Including density reduced these errors to 1.39 and 1.56, respectively. The two solid densities differ by only 0.03 g/cm\textsuperscript{3}, compared with a solid--brine density contrast of approximately 1.6 g/cm\textsuperscript{3}; mixture density is therefore particularly sensitive to porosity. Joint physical inversion reduced the porosity MAE relative to the density mixing relation alone by only about 0.09 and 0.07 percentage points at the two wells. A linear density--PHIT regression calibrated at the training wells yielded smaller MAEs at both test wells. Inversion of the gamma-ray proxy from velocities alone gave MAEs of 21.62 and 27.33 percentage points, with roughly 60\% of the estimates at each well reaching a bound. Including density reduced the errors to 16.81 and 13.18 percentage points. These results indicate that mapping clay content spatially from these elastic observables would require independent lithological constraints.\par

We also calibrated a prescribed four-group solid-mixture model against the training-well ELAN interpretations, allowing the moduli and densities of quartz, feldspar, clay, and the remaining minerals to vary. The model was fitted to 884 training samples and evaluated on 216 depth-block validation samples. Inversion using both velocities and density yielded porosity and solid-clay MAEs of 1.50 and 14.44 percentage points, respectively, compared with 2.54 and 6.11 when simply assigning the training mean of each formation. Density adds a constraint on pore volume, whereas formation information alone provides the more accurate estimate of solid clay in this comparison.\par

The two test-well inversion experiments differ in sampling, the freedom allowed in the endmember moduli, and the elastic observations used for inversion. In a separate recalibration of the stiff-sand model over the full available native interval, the porosity RMSEs at VW1 and VW2 were 1.93 and 2.19 percentage points, close to the corresponding values of 1.93 and 2.17 in the common window. For these wells under pre-injection brine saturation, the largest gains in cross-well prediction result from calibrating the endmembers within the stiff-sand model. Although the generated equations reveal zonal differences in the need for a lithology proxy, changing the source of candidate equations did not improve test-well porosity predictions.\par

\section{Discussion}

The representation of a rock-physics relation can substantially affect the difficulty of structural recovery. For instance, the Wyllie relation is linear in the endmember contributions when expressed in slowness but takes a rational form when expressed in velocity. Both representations can describe the same velocity response. For effective-medium relations, the difficulty of recovery also depends on the physical operations included in the vocabulary. When the numerical DEM solution is available as a primitive operation, the search can focus on the choice of frame relation and the data may constrain the pore-shape parameter. If only elementary arithmetic operations are available, the generator must also construct the functional dependence of the moduli on porosity. The in-corpus and template-exclusion experiments in Tables~\hyperref[tab5]{5} and \hyperref[tab6]{6} therefore address different levels of constitutive model recovery.\par

A velocity or dispersion curve often constrains a combination of parameters rather than each parameter individually. In the Hertz--Mindlin relation, the cube of the bulk modulus is proportional to the square of the coordination number. If the prefactor is also adjustable, multiple combinations of the prefactor and coordination number can reproduce the same pressure dependence. When the coordination number varied among samples as a measured input, the highest-ranked program recovered the factor $18\pi^2$ in the denominator. Similarly, the characteristic frequency of squirt flow depends on $\alpha^2 K_f/\eta$, which a single curve constrains more directly than the individual crack aspect ratio or fluid viscosity. The pressure dependence of sandstone elasticity itself changes as compliant pores close (\citealp{MacBeth2004}; \citealp{Shapiro2003}). Fixing independently measured viscosity and sharing endmember moduli among curves from the same mineral frame are ways to concentrate the fit on parameter combinations that the measurements can resolve.\par

The laboratory tests reveal different limitations in predicting stiffness and dissipation. The squirt-flow program reproduces the increase in stiffness with frequency for tight sandstone and granite, but extensional loss is more sensitive to the location and width of the relaxation peak. In the separate tight-sandstone experiment, the response kernels improved loss prediction at 50--200 Hz for glycerol saturation, whereas linear extrapolation in log frequency was more accurate for brine saturation. In the absence of observations between 200 Hz and 1 MHz, the ultrasonic modulus constrains only the high-frequency stiffness. Extending these results to seismic P-wave attenuation would require accounting for the different strain fields and length scales sampled by extensional and propagating-wave measurements.\par

For reservoir characterization, identifying the rock properties that control velocity is important in addition to minimizing porosity inversion error. Both diagenesis and clay content influence sandstone velocity (\citealp{TosayaNur1982}), and empirical relations among P-wave velocity, S-wave velocity, and density vary with lithology (\citealp{GardnerEtAl1974}; \citealp{CastagnaEtAl1985}; \citealp{GreenbergCastagna1992}). In the upper Decatur zone, the P-wave velocity residual after subtraction of the porosity term decreases with the gamma-ray proxy. Including the proxy reduces the velocity error at the two test wells by 150 and 198 m/s, respectively. The training-well mineral interpretations indicate that both clay minerals and potassium-bearing feldspar may contribute to the gamma-ray response. The term thus indicates compositional sensitivity rather than a uniquely identified clay contribution. In the lower zone, the shear velocity--porosity trend persists across wells, whereas the middle-zone shear relation transfers poorly even between the training wells. Since the zones span stratigraphic units, the equations describe the effective responses of the sampled intervals.\par

The performance of porosity inversion depends on both the slope of the impedance--porosity relation and the range of impedances it can represent. Although some generated equations capture the zonal velocity trends, their inverse solutions reach a porosity bound at many depths. Within the same traveltime window, the stiff-sand model with endmembers calibrated separately by zone gives the lowest porosity errors at both test wells. Extending these borehole-scale relations to interwell seismic impedance would require zonal and compositional information at the corresponding spatial resolution.\par

\section{Conclusions}

RPM-GPT represents classical rock-physics relations as executable constitutive programs and compact equations, allowing their structures to be selected and their parameters to be estimated from elastic observations. For models present in the program corpus, the generating structure ranked first in 664 of 675 trials across five independent training runs. When each target compact-equation template was excluded in turn, 18 of 40 searches with a larger sampling budget yielded a strict structural match and 32 satisfied the extrapolation criterion. An algebraically equivalent expression for the Pride frame extrapolated exactly. In a noisy DEM example, a power law approximated the modulus trend but did not retain the dependence on pore shape. Accurate prediction alone therefore does not guarantee structural recovery.\par

The laboratory and field applications illustrate distinct limits of model recovery from elastic observations. For the laboratory data, reproducing the frequency dependence of stiffness was insufficient to recover the loss peak. At Decatur, the compositional dependence of upper-zone P-wave velocity and the porosity dependence of lower-zone S-wave velocity, identified at the training wells, were supported by observations at both test wells. The poor transfer of the middle-zone shear relation and the lower inversion errors obtained with the recalibrated stiff-sand model define the limits of these field results. The explicit equations help identify intervals in which compositional information is needed, intervals in which porosity alone captures a transferable velocity trend, and the extent to which the available logs constrain cross-well porosity inversion.\par

\section*{Data and code availability}\phantomsection\addcontentsline{toc}{section}{Data and code availability}

The four-well logs and reference model are from the Mendeley Data release of \citet{Liu2024}, version 2. Petrel formation tops and the CCS1 ELAN mineral interpretation are from \citet{SINTEF2022}. The CCS2 ELAN interpretation is from the Illinois SMART-II archive used by \citet{BondarenkoEtAl2026}. The laboratory data are from workbooks DS03 and DS05 of \citet{YinEtAl2017}, the Stanstead granite data of Popoola et al. (\citeyear{PopoolaEtAl2024}, \citeyear{PopoolaEtAl2025}), and the tight-sandstone measurements of \citet{HeEtAl2025}. PHIT at the original log depths provides the porosity reference for all four wells.\par

A generative AI tool assisted with code implementation and language editing.\par

\pdfbookmark[1]{References}{rpm.references}
\bibliographystyle{apacite}
\bibliography{references}
\end{document}